\documentclass[trackchanges, twocolumn]{aastex701}
\usepackage{subcaption}
\usepackage{amsmath}
\usepackage{float}  % add this in your preamble
\usepackage[T1]{fontenc}

\begin{document}

\title{A Multi-Component Calibration Framework for the Long-Term Stability of MAROON-X}

\author[orcid=0000-0003-4508-2436]{Ritvik Basant}
\affiliation{Department of Astronomy \& Astrophysics, University of Chicago, Chicago, IL 60637, USA}
\email[show]{rbasant@uchicago.edu}  
\correspondingauthor{Ritvik Basant}

\author[0000-0003-4526-3747]{Andreas Seifahrt}
\affiliation{Gemini Observatory/NSF NOIRLab, 670 N. A'ohoku Place, Hilo, HI 96720, USA}
\email{}

\author[0000-0003-4733-6532]{Jacob L.\ Bean}
\affiliation{Department of Astronomy \& Astrophysics, University of Chicago, Chicago, IL 60637, USA}
\email{}

\author[0009-0005-1486-8374]{Tanya Das}
\affiliation{Department of Astronomy \& Astrophysics, University of Chicago, Chicago, IL 60637, USA}
\email{}

\author[0009-0006-6314-3967]{Dane Zielinski-Nicolson}
\affiliation{School of Mathematical and Physical Sciences, Macquarie University, NSW 2109, Sydney, Australia}
\email{}

\author[0000-0002-4410-4712]{Julian St{\"u}rmer}
\affiliation{Landessternwarte, Zentrum f{\"u}r Astronomie der Universität Heidelberg, K{\"o}nigstuhl 12, D-69117 Heidelberg, Germany}
\email{}

\author[0000-0002-4046-987X]{Christian Schwab}
\affiliation{School of Mathematical and Physical Sciences, Macquarie University, NSW 2109, Sydney, Australia}
\email{}

\author[0009-0003-2931-9525]{Ze'ev Vladimir}
\affiliation{Department of Astronomy and Steward Observatory, University of Arizona, 933 North Cherry Avenue, Tucson, AZ 85721, USA}
\affiliation{Department of Astronomy \& Astrophysics, University of Chicago, Chicago, IL 60637, USA}
\email{}

\author[0000-0002-4671-2957]{Rafael Luque}
\affiliation{Department of Astronomy \& Astrophysics, University of Chicago, Chicago, IL 60637, USA}
\affiliation{Instituto de Astrofísica de Andalucía (IAA-CSIC), Glorieta de la Astronomía s/n, 18008 Granada, Spain}
\email{}

\author[0000-0002-3852-3590]{Lily L.\ Zhao}
\affiliation{Department of Astronomy \& Astrophysics, University of Chicago, Chicago, IL 60637, USA}
\affiliation{Department of Physics and Astronomy, Barnard College, Columbia University, NY 10027, USA}
\affiliation{NHFP Sagan Fellow}
\email{}

\author[0000-0003-0534-6388]{David Kasper}
\affiliation{Department of Astronomy \& Astrophysics, University of Chicago, Chicago, IL 60637, USA}
\email{}

\begin{abstract}
%Modern radial velocity spectrographs routinely achieve sub-m\,s$^{-1}$ precision, enabling the detection of potentially habitable planets. However, maintaining such sensitivity over long observational baselines remains challenging.
The detection of Earth analogues with the radial velocity technique requires pushing wavelength calibration to new levels of stability. In principle, Laser Frequency Combs (LFCs) provide a stable and accurate source of wavelength calibration and therefore offer a path toward the required level of calibration. Despite their advantages, LFCs as applied to astronomical spectrographs are prone to reliability issues, instabilities, and systematic effects that require detailed analysis. These issues benefit from cross-validation against independent wavelength calibration sources. Here, we characterize the two wavelength calibration sources used by MAROON-X, a Fabry-P\'erot etalon and an LFC. The etalon has near-zero downtime and is highly stable on short timescales, whereas the LFC provides greater stability over longer baselines but more significant short-term variations. We therefore develop a calibration framework that uses the LFC to track and correct the long-term drift of the etalon. Our analysis identifies three primary contributions to the etalon drift: an achromatic bulk drift due to shrinkage of the spacer ($\sim$1.6~\,cm\,s$^{-1}$\,d$^{-1}$), a chromatic drift arising from the etalon coatings, and a primarily achromatic temperature-dependent drift ($\sim-12$~m\,s$^{-1}$\,$^\circ$C$^{-1}$). The achromatic bulk and chromatic drifts are qualitatively consistent with theoretical predictions. We demonstrate this new calibration framework using observations of the chromospherically quiet star HD\,3651, obtaining temperature-decorrelated residual RMS values of $78$ and $77$ cm\,s$^{-1}$ in the red and blue arms of MAROON-X, respectively, comparable to contemporaneous measurements from other EPRV instruments such as NEID. Our tests also reveal several fiber-dependent systematics that highlight the need for further improvements in the calibration framework.
\end{abstract}

%together giving a drift rate of 1.67 and 1.44~\,cm\,s$^{-1}$\,d$^{-1}$ in the red and blue arm, respectively



\section{Introduction} 

Since the discovery of the first exoplanet around a Sun-like star in 1995 \citep{1995Natur.378..355M}, the radial velocity (RV) technique has seen steady improvement. The RV technique measures the tiny Doppler shifts in a stellar spectrum induced by the star's periodic orbital motion around the star - planet barycenter. These measurements constrain the orbital period, eccentricity, argument of periastron, time of periastron passage, and the minimum mass of the planet. Although the latest generation of high-resolution spectrographs has achieved remarkable sensitivity to close-in, low-mass terrestrial planets around M dwarfs \citep[e.g.,][]{ProxCen2022, 2025ApJ...982L...1B, 2025AJ....170..335B, 2026MNRAS.545f1703T}, maintaining such a level of precision and stability over longer baselines remains a significant challenge \citep[see e.g.,][]{2016PASP..128f6001F, 2025MNRAS.539.3301S, 2025A&A...700A.174F, 2026ApJS..282...71Z}. 

One of the most promising approaches for improving the long-term precision of RV spectrographs is the use of laser frequency combs \citep[LFCs;][]{ref:udem_2000,2010MNRAS.405L..16W, 2012Natur.485..611W}. An LFC produces a series of uniformly spaced, narrow emission lines whose frequencies are described by two fundamental parameters: the repetition frequency $f_{\rm rep}$, which sets the spacing between the adjacent lines, and the carrier-envelope offset frequency, $f_0$, which determines the absolute frequency offset of the comb. The frequency of the $n$th comb line is therefore given by
\begin{equation}
f_n = n \cdot f_{\rm rep} + f_0 ,
\label{eq:lfc}
\end{equation}
where $n$ is the integer mode number. Both $f_{\rm rep}$ and $f_0$ can be stabilized by using an \(f\text{-}2f\) self-referencing interferometer and a radio frequency reference tied to an atomic standard, allowing the absolute frequencies of the comb lines to be known a priori to a relative precision of $\sim10^{-12}$ \citep{2007MNRAS.380..839M}. Several implementations of this principle have been demonstrated for the calibration of astronomical spectrographs, including mode-locked lasers with Fabry-P\'erot filtering \citep{2008Sci...321.1335S} and electro-optic modulation-based frequency combs \citep{Ref:Metcalf_2019}. Regardless of the implementation, the resulting comb spectrum provides a highly stable and reproducible wavelength reference capable of supporting photon-noise-limited RV precision at the \(\lesssim10~\mathrm{cm\,s^{-1}}\) level \citep{2007MNRAS.380..839M}.

In practice, however, unlocking the higher precision that LFCs offer compared to traditional calibration methods such as ThAr and Fabry-P\'erot etalons requires a careful assessment and treatment of several practical effects, including limited wavelength coverage in the blue ($\lambda < 500$~nm), time-dependent variations in the background and comb-line intensities \citep[see e.g.,][]{2021A&A...646A.144S, 2026MNRAS.548ag426S}, and increased modal noise from the highly coherent LFC signal. When these effects are properly accounted for, LFCs can serve as powerful diagnostics of the spectrograph, enabling the identification of otherwise unseen instrumental effects such as position-dependent and non-Gaussian variations in the line-spread function, CCD inhomogeneities, and wavelength-calibration systematics \citep[see e.g.,][]{2012MNRAS.422..761M, 2021A&A...645A..23Z, 2024NatCo..15.7614L, 2024MNRAS.530.1252S}. 

In this work, we focus on MAROON-X \citep{2016SPIE.9908E..18S, 2018SPIE10702E..6DS, 2020SPIE11447E..1FS, 2022SPIE12184E..1GS}, a high-resolution, extreme-precision radial-velocity (EPRV) spectrograph installed on the 8.1-m Gemini North telescope on Maunakea, Hawai‘i. The primary wavelength calibrator and instrumental drift reference for MAROON-X is a Fabry-P\'erot etalon illuminated by a white-light super-continuum laser source through a single mode fiber \citep{2017JATIS...3b5003S}. The etalon light can be injected both into the science fiber at the telescope and a simultaneous calibration fiber to facilitate the correction of instrumental drifts simultaneously with all science exposures. Although MAROON-X is also equipped with an LFC \citep{2025AJ....169..253B}, it has not yet been incorporated into the standard wavelength solution model of the data reduction pipeline, owing to the lack of a thorough characterization of the system. However, the availability of both calibration sources enables a cross-comparison of the two wavelength-calibration methods and provides a means of assessing the etalon's long-term stability. We exploit this complementary information to characterize both calibration sources in detail and to introduce a multi-component calibration approach that tracks the evolution of the etalon and improves long-term wavelength stability.

The paper is organized as follows. Section~\ref{sec:observations} summarizes the data used in this study. Section~\ref{sec:LFC-problems} discusses the current limitations of the MAROON-X LFC and the strategies adopted to mitigate them. Section~\ref{sec:LFC-etalon} presents our approach for using the LFC to track the etalon and thereby improve the long-term precision of MAROON-X. We compare the measured long-term etalon drift with predictions from Zerodur relaxation models in Section~\ref{subsec:bulk_drift}, and the measured chromaticity of the drift with coating models in Section~\ref{subsec:Theory_Chromatic}. In Section~\ref{subsec:test-on-real-data}, we apply the calibration approach to MAROON-X RVs of HD\,3651, a bright, chromospherically quiet star. We discuss the limitations of our analysis in Section~\ref{sec:discussion} and summarize our conclusions in Section~\ref{sec:conclusions}.

\section{Observations} \label{sec:observations}

MAROON-X is a fiber-fed, high-resolution ($R\sim85,000$) EPRV spectrograph. Its wavelength coverage is divided between two optical arms, dubbed red (647 -- 921~nm) and blue (490 -- 678~nm), each with its own camera, cross-disperser, and CCD detector. The instrument has five rectangular fibers: the first fiber transmits the sky background, the central three (fibers 2-4) the light from the science target, and the fifth is the simultaneous calibration fiber. Stellar light is injected into an octagonal fiber at the telescope and a micro-lens based pupil slicer divides the pupil image emerging from this fiber into three slices, which are then projected onto the three science fibers. The slicer swaps image and pupil space and thereby acts as a double-scrambler. The three science fibers and the simultaneous calibration fiber can each be illuminated by either the etalon or the LFC.

MAROON-X uses a five-letter code to denote the light source in each of its fibers. \textit{D} stands for dark, \textit{E} for etalon, \textit{L} for LFC, \textit{S} for sky background, \textit{O} for object (typically stellar light), and \textit{T} for ThAr. As part of the daily calibration sequence, MAROON-X acquires three types of calibration exposures: DEEEE, in which the three science fibers and the calibration fiber are illuminated by the etalon; DLLLL, in which all but the sky background fiber are illuminated by the LFC; and DLLLE, in which the three science fibers are illuminated by the LFC while the calibration fiber is illuminated by the etalon. The sky fiber does not receive light (``dark'') during these calibration exposures. The calibration frames are acquired both before the start and after the end of each observing night. During science observations, the simultaneous calibration fiber is illuminated by the etalon, which is used for instrument drift correction.

The current data reduction pipeline uses only the DEEEE exposures to construct a master wavelength solution for each fiber. These wavelength solutions are derived independently for each fiber and echelle order using cubic splines with 30 equally spaced knots per order. For each science observation, the instrumental drift is determined by comparing the positions of the etalon lines in the simultaneous calibration fiber in the science frame with the etalon lines in the simultaneous calibration fiber of the DEEEE calibration frame closest in time. The differences are fitted with a cubic spline with only three knots per order to avoid overfitting. The measured drift is then assumed to be common to all fibers, and it is applied directly to the wavelength solution of the three science fibers. 

In this study, we use the DLLLE exposures, which enable a direct cross-comparison between the LFC and etalon calibration sources. By treating the DLLLE frames like science observations, that is, by applying the same drift correction as outlined above, we effectively eliminate the spectrograph drift in the analysis. We analyze 440 DLLLE exposures from the red and blue arms, respectively, obtained between 10 April 2025 and 12 September 2025. We additionally use contemporaneous telemetry recorded by MAROON-X, including the temperature of the etalon, measured by a PT100 temperature sensor mounted near the etalon cell.

\section{MAROON-X LFC: Diagnostics and Current Status} \label{sec:LFC-problems}

The MAROON-X LFC is a 19~GHz mode-locked fiber laser system supplied by Menlo Systems. The source comb is generated by a ytterbium-doped fiber laser with a native repetition rate of 250~MHz. A series of three wavelength-locked Fabry-P\'erot cavities filters this native spectrum to increase the mode spacing to the desired 19~GHz, matching the resolution of MAROON-X. The filtered comb is subsequently amplified and spectrally broadened in a tapered photonic crystal fiber (PCF), producing a comb that spans a wavelength range of 510-950~nm. The generated comb frequencies follow the relation given in Equation~\ref{eq:lfc}. Both $f_{rep}$ and $f_0$ are independently stabilized via phase-locked loops and ultimately referenced to a Rubidium frequency standard (model SRS FS725), which in turn is phase-locked to an external GPS signal, ensuring both short-term and long-term frequency stability\footnote{Menlo Systems AstroCombs Manual}. The broadband intensity distribution of the LFC spectrum is shaped by a Spatial Light Modulator (SLM) prior to injection into the spectrograph, allowing the per-order flux to be approximately uniform across the detector. The LFC spectrum is delivered in an endlessly single-mode (ESM) fiber which is butt-coupled to a standard multi-mode fiber at the MAROON-X calibration unit. To suppress the modal noise produced by injecting a highly coherent signal into a multi-mode fiber, two commercial mode scramblers are used in series. The same setup is applied to the etalon spectrum. 

In the following subsections, we describe four instrumental effects identified during routine monitoring of the LFC data that have direct implications on the quality of the wavelength calibration achievable with the LFC.

\subsection{SLM-Cryocooler Beat Frequency (Pre-April 2025)}
\label{subsec:SLM-beating}

\begin{figure*}[t!]
    \centering
    \includegraphics[width=\textwidth]{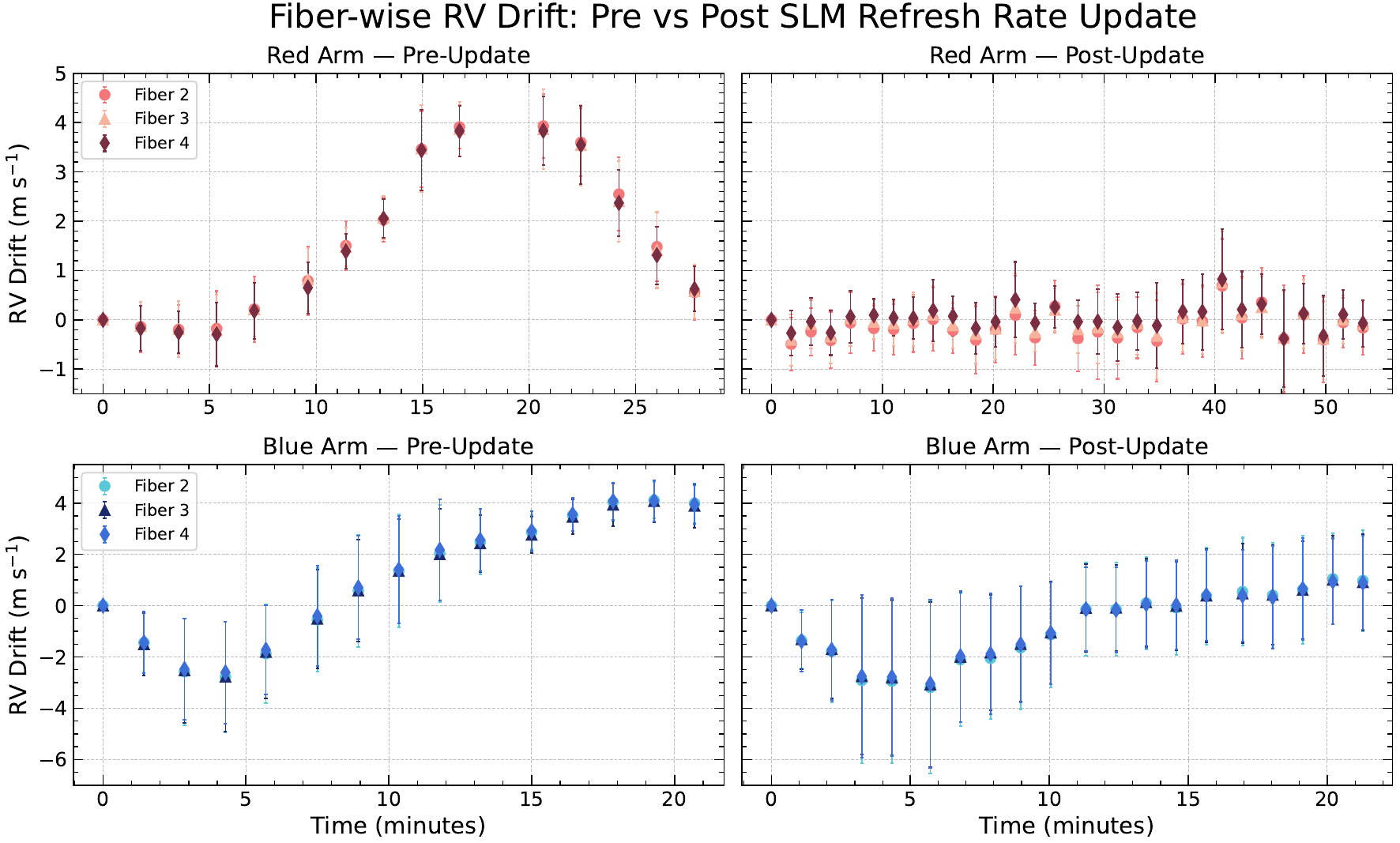}
    \caption{Fiber-wise difference between the RV drift measured by the etalon (fiber 5) and by the LFC (fibers 2, 3, and 4) in March 2025 (Pre-Update) and April 2025 (Post-Update) for the red arm (top) and blue arm (bottom), averaged over echelle orders and relative to the first frame. Left: Quasi-periodic drift patterns caused by an interference effect between the refresh rate of the SLM and the cryocooler vibration frequency. Right: Residual drifts after the SLM refresh rate was tuned away from the cryocooler vibration frequency, showing a significant reduction in the beat pattern. Error bars represent the order-to-order scatter in the drift difference at each timestamp. The blue arm shows a larger scatter that varies more strongly with time than the red arm, particularly in orders at the shorter wavelength end where the SNR of the LFC spectrum decreases.}
    \label{fig:beating}
\end{figure*}

During the routine analysis of the LFC calibration data acquired in 2024, we noticed that the RV drift (i.e., the shift in line positions in velocity space) tracked by the science fibers illuminated with the LFC (fibers~2, 3, 4) and the simultaneous etalon reference (fiber~5) had a varying offset between them from day to day that exceeded the expected etalon drift. To investigate this discrepancy, we acquired calibration sequences in March 2025, consisting of a continuous series of DLLLE frames spanning approximately 30~min each in the red and blue arms independently. We measured the drift of each fiber in each frame relative to the first via cross-correlation of the extracted spectra, with the centroid shift converted from pixel to velocity space using a fixed wavelength solution. The difference in the drift between the LFC fibers and the etalon fiber revealed a quasi-periodic modulation on a timescale of $\sim$30~min and a peak-to-peak amplitude of $\sim$4~m/s in the red arm, and $\sim$7~m/s in the blue arm.

We immediately suspected this to be a beating pattern between two higher frequency signals. The SLM employed for flattening the LFC spectrum is a commercial device, originally used in display applications like projectors, that operates at a fixed screen refresh rate. The MAROON-X CCD cryocoolers have a fundamental vibration frequency of 60~Hz and a first overtone at 120~Hz. When the SLM refresh rate coincides with or is harmonically related to the cryocooler frequency, an interference pattern arises between the two frequencies. Because the cryocooler vibration frequency and phase are subject to slow drifts over time, the beat period is not strictly constant, giving rise to the observed quasi-periodic RV modulation. A similar effect was previously reported for the EXPRES spectrograph \citep{ref:Blackman_2020}, where the SLM correction frequency of 120~Hz coincided with the cryocooler vibration frequency, producing a beat pattern with an amplitude of 3 -- 7.5~m/s in the derived wavelength solution. For EXPRES, the issue was resolved by shifting the SLM refresh rate to 110~Hz, increasing the beat frequency to 10~Hz and effectively averaging out the modulation within a single LFC exposure.

Following the same strategy, the SLM correction frequency of the MAROON-X LFC was tuned away from the cryocooler vibration frequency. Figure~\ref{fig:beating} shows the fiber-wise RV drift before (left) and after (right) this adjustment. The quasi-periodic modulation is significantly suppressed after the change, with the RMS of the residual drift across fibers and the observation sequence falling to $\sim$1~m/s in the blue arm and $\sim$0.5~m/s in the red arm.

\subsection {Order-dependent Outliers in the Red Arm}
\label{subsec:outliers}

To further characterize the LFC behavior following the SLM refresh rate change, a dedicated sequence of 30 DLLLE frames in red and 20 frames in blue was acquired in April 2025. Cross-correlating each consecutive pair of frames revealed persistent outliers in echelle orders 76-79 of the red arm, corresponding to a wavelength range of approximately 769.7 -- 812.1 nm. These orders exhibited inter-frame drifts larger than that seen for surrounding orders across all the LFC illuminated fibers, observed across the full sequence. Inspection of the real-time, low-resolution spectrum that is used by the LFC to actively control the SLM to flatten the output spectrum revealed the presence of ripples in the LFC intensity localized around $\sim$800~nm, coinciding with the wavelength range of the outlier orders. The frequency of those ripples appears to exceed the resolution of the SLM and changes over timescales of a few seconds. This effect manifests as frame-to-frame flux variations in the affected echelle orders and consequently, RV scatter in the cross-correlation.

\begin{figure}
    \centering
    \includegraphics[width=\columnwidth]{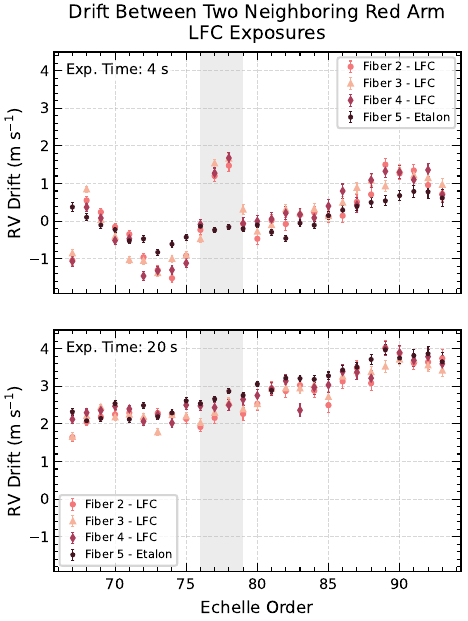}
    \caption{RV drift measured between two single neighboring LFC exposures taken $\sim$3~min apart in the red arm, with two different exposure times. Top: At 4\,s exposure, order-dependent outliers are visible, likely associated with localized fluctuations in the SLM response. Bottom: A comparable neighboring frame pair at 20\,s exposure, showing a more uniform drift distribution across orders. Fibers~2-4 are illuminated by LFC and fiber~5 is illuminated by etalon. TThe gray shaded region highlights the outlier orders 76–79.}
    \label{fig:Short_Term_Drift}
\end{figure}

To assess whether the outlier amplitude is exposure time dependent, we compared two sets of neighboring frame pairs with different exposure times: 4\,s and 20\,s in the red arm, with consecutive frames separated by $\sim$3~minutes in both cases. As seen in Figure~\ref{fig:Short_Term_Drift}, the outlier orders show drifts up to $\sim$1.5~m/s in the shorter exposures, whereas at the longer exposure times the order dependent outliers are significantly suppressed and the drift distribution becomes more uniform across orders. This behavior suggests that the SLM intensity fluctuations at these wavelengths may be averaged out over the duration of a longer exposure, though a more systematic study varying the exposure time would be needed to confirm this.

\subsection{Fiber Injection Positioner Instability}
\label{subsec:positioner}

\begin{figure*}[t!]
    \centering
    \includegraphics[width=1\textwidth]{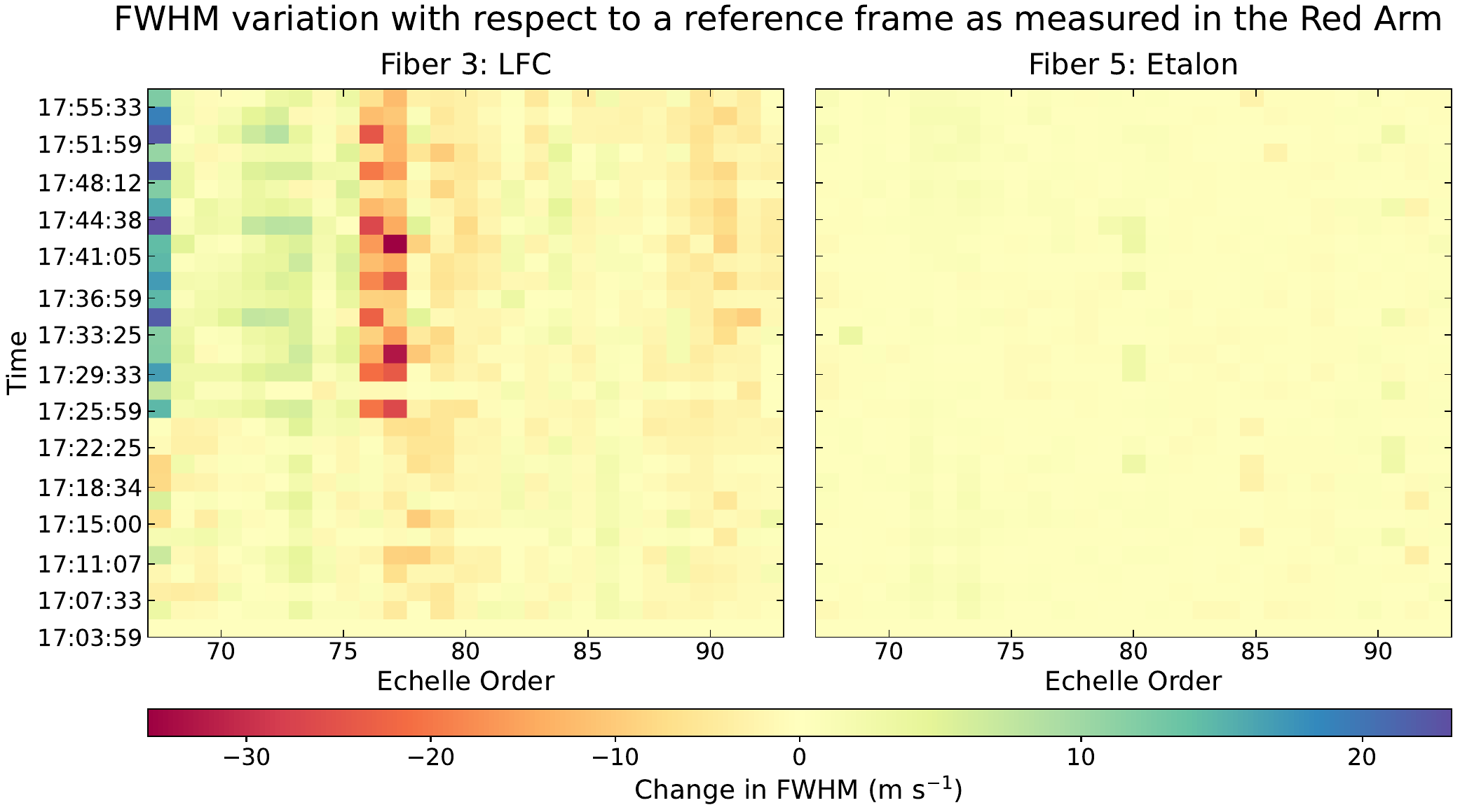}
    \caption{Order and time-resolved change in the mean FWHM of the LFC lines in the red arm, computed as a difference with respect to the first frame in a sequence of 30 exposures. Left: Line-width for the LFC lines in fiber~3. Right: Line-width for the etalon lines in fiber~5.}
    \label{fig:LFCfwhm}
\end{figure*}
%\vspace{\floatsep} % Standard spacing between stacked figures

\begin{figure}[tb]
    \centering
    \includegraphics[width=\columnwidth]{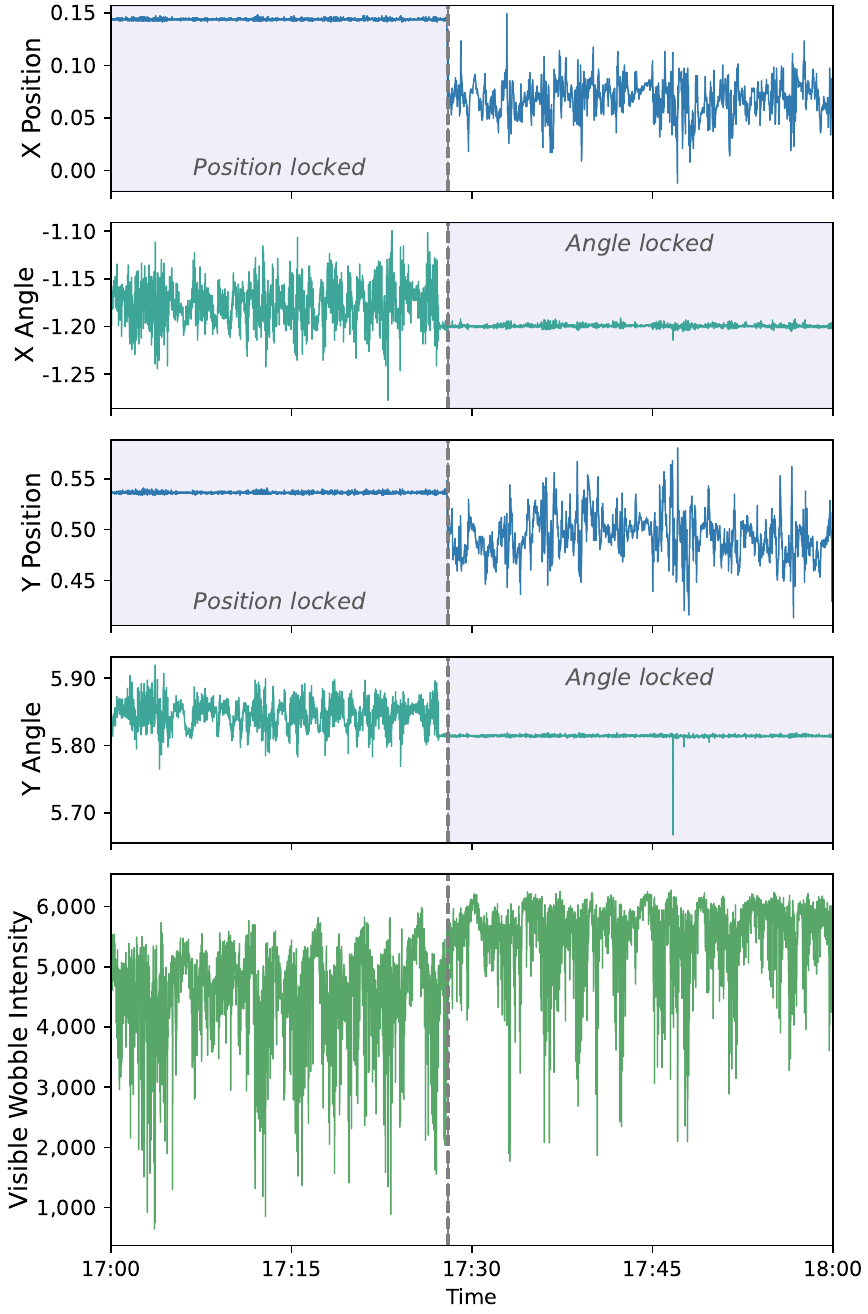}
    \caption{LFC telemetry showing the coupling parameters of the free-space beam into the PCF over the same time span as shown in Figure~\ref{fig:LFCfwhm}. From top to bottom: X position, X angle, Y position, and Y angle of the beam injection, followed by the output intensity over the visible part of the comb spectrum. For the first 26 minutes, the LFC held the position of the beam injection constant and optimized the injection angle; at 17:22 it locked the angle and optimized the position. Despite much larger intensity variations over time, the impact on the measured comb spectrum only occurred during the second half of this time period.}
    \label{fig:LFC-ancillary}
\end{figure}

While investigating the origin of the order-dependent outliers, we examined the time-resolved line-widths (FWHM) of the LFC lines across the sequence of 30 frames from April 2025. For each frame, the mean FWHM of the LFC lines was computed by averaging all lines within each spectral order, and the change in FWHM relative to the first frame was calculated. Figure~\ref{fig:LFCfwhm} shows these differences for fiber~3 illuminated by the LFC and fiber~5 illuminated by the etalon.

The LFC spectrum exhibits a sudden, step-like change in line-width after 17:22:25\,UTC, affecting most of the orders simultaneously. In contrast, the etalon spectrum in fiber 5 shows no corresponding discontinuity, confirming that the change originates within the LFC rather than in the spectrograph itself. Cross-referencing the FWHM jump with the telemetry data recorded by the LFC (Figure~\ref{fig:LFC-ancillary}) revealed that a change in the automated re-optimization of the light injection into the PCF was triggered around the same time. The fiber injection system of the LFC optimizes the  position ($X,Y$) and beam angle ($\Theta_X, \Theta_Y$) at the fiber entrance to maximize the coupling efficiency of the LFC output into the PCF. This is done sequentially for position and angle, each in a wobble-type pattern. At the time of the FWHM change, the system switched from one optimization cycle (angle) to the other (position). The wobble in injection position has evidently an impact on the comb line positions, which when averaged over the integration time of the spectrograph, manifests as a change in FWHM. The re-optimization appears to have been triggered by an automated routine in the LFC control software, despite the system already operating above its minimal flux threshold below which the injection into the PCF is automatically optimized. 

\subsection{Issues related to the PCF}
\label{subsec:pcf}
\begin{figure}
    \centering
    \includegraphics[width=\columnwidth]{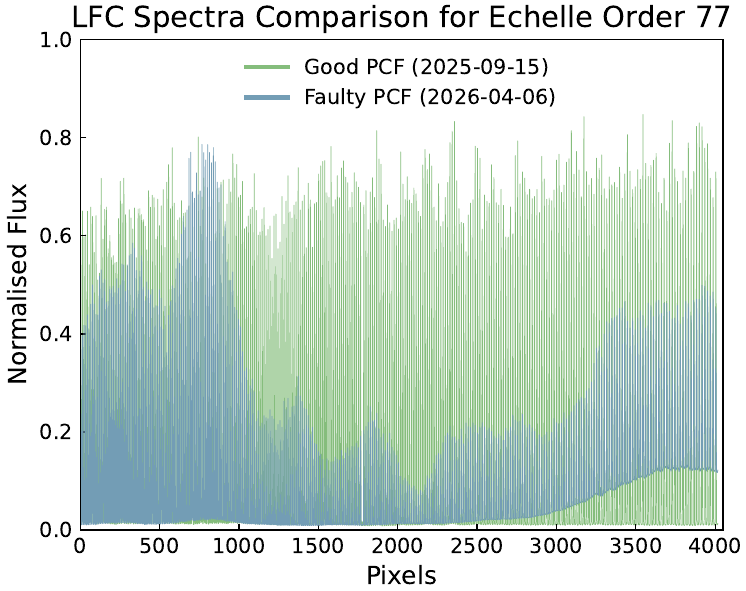}
    \caption{Comparison of blaze-corrected 1D LFC spectra for order 77 (789.7--801.6~nm). With the 2025 PCF (green), the comb lines show
    uniform flux across the full order, whereas the 2026 PCF (blue) shows a strongly non-uniform flux distribution and an elevated background.}
    \label{fig:pcf}
\end{figure}

In November 2025, the PCF used for the spectral broadening burned out and was replaced with a new unit in February 2026. Subsequent analysis of the LFC calibration frames acquired with the new PCF revealed anomalous behavior in spectral orders 72-78, which cover a wavelength range of 779.6 -- 857.3~nm. As seen in Figure~\ref{fig:pcf}, the extracted 1D spectrum from the 2026 PCF shows non-uniform flux distribution with elevated background flux and a pronounced fringing pattern across the affected orders, in contrast to the smooth spectra with low background obtained with the 2025 PCF. Initial inspection suggested possible SLM malfunction, given the spatial overlap between the affected orders and the SLM response feature mentioned in subsection~\ref{subsec:outliers}. However, diagnostic checks conducted by Menlo Systems confirmed that the replacement PCF itself was faulty, likely due to a manufacturing defect. A new PCF was subsequently installed. This fiber was from a different production run and did not show the same anomalous behavior.

%\subsection{LFC as an Absolute Calibration Source} \label{subsec:LFC-noise}

\section{LFC anchored etalon as a Long-Term calibration source}\label{sec:LFC-etalon}

%[ORIGINAL VERSION] Persistent malfunctions in the MAROON-X LFC, particularly those associated with the SLM, introduce small variations in the observed comb spectra. These variations bias the fitted line centroids, causing apparent shifts in their positions on the CCD. Consequently, the LFC cannot serve as a reliable absolute wavelength reference, necessitating the continued use of the Fabry–P\'erot etalon as the primary calibration source.

%[Lily's (?) version] Several such LFC malfunctions, particularly those associated with the SLM, introduce substantial and variable background noise into the raw LFC spectra. This background contamination can bias the fitted centroids of individual comb lines by altering their apparent positions on the CCD in response to short-timescale fluctuations in the injected background flux. As a result, these issues limit the LFC's ability to provide a stable absolute wavelength reference. Furthermore, when such malfunctions occur during MAROON-X observing periods, resolving them can require extended maintenance and downtime. During these intervals, when the LFC is offline, MAROON-X must rely on the slowly drifting etalon as its primary wavelength calibration reference.

%[SUGGESTION]
During the first six years of operations, MAROON-X relied on the white-light etalon as its primary wavelength calibrator, both for wavelength calibration as well as for instrumental drift correction. Although the etalon is very stable on short timescales ($<$30~cm/s on timescales of several weeks), it evolves on longer timescales, which primarily manifests as two types of drift: (1) the bulk achromatic drift that arises due to the shrinkage of the Zerodur spacer (see Section~\ref{subsec:bulk_drift}), and (2) the chromatic drift that originates from changes in the mirror coatings of the etalon and thus a variable effective cavity length as a function of wavelength (see Section~\ref{subsec:Theory_Chromatic}). The MAROON-X etalon parameters, physical spacer thickness and chromatic cavity length, were measured in 2020 and have since been held fixed in the wavelength-calibration pipeline. Over time, the bulk achromatic drift accumulates and, to first order, introduces a linear trend in the on-sky RVs for stars observed by MAROON-X \citep{2025AJ....169..253B}.  

While the bulk drift of the etalon can be measured using ThAr data over many months \citep[see Figure~2 of][]{2025AJ....169..253B}, the chromatic drift, even on an order-by-order basis, cannot be reliably recovered \citep[see Figure~3 of][]{2025AJ....169..253B} due to the limited information density and compromised spectral fidelity of modern ThAr HCLs resulting from oxide contamination \citep{10.1117/12.2312286}.

In contrast, the high line density, spectral fidelity, and long-term stability of the LFC allow us to measure the bulk and chromatic drift of the etalon on timescales of weeks. The MAROON-X LFC was thus intended to serve as the ultimate reference for anchoring the etalon wavelength solution, but not as a replacement for the white-light etalon. In particular, the bluest orders of MAROON-X are by design outside the LFC's defined spectral range in order to prolong the lifetime of the PCF.

However, the intended approach of anchoring the etalon to the LFC over its operational wavelength range proved impractical due to the systematic issues described above, recurring LFC malfunctions, and a time-variable blue cutoff wavelength. Furthermore, when malfunctions occur during MAROON-X observing periods, resolving them can require extended maintenance and downtime and, in extreme cases, compromise the thermal stability of the spectrograph, which is installed in the same room as the LFC.

%While the intention was to substitute the LFC for the etalon to provide the nightly master wavelength solution over its operational wavelength range, the systemic issues, as demonstrated above, as well as re-occurring LFC malfunctions, and a time-variable blue cut-off wavelength of the LFC made this approach unpractical. Furthermore, when malfunctions occur during MAROON-X observing periods, resolving them can require extended maintenance and downtime and in extreme cases compromise the thermal stability of the spectrograph, as it is installed in the same room as the LFC. 

We thus continue to use the white-light etalon as the primary wavelength calibrator but use the LFC to track its behavior and correct the etalon parameters over time.
 
The DLLLE frames provide a way to benchmark the etalon against the LFC in the same exposure, thus removing the majority of instrumental drift of the spectrograph that could otherwise compromise the measurements. 
To cross-compare the two calibration sources, we first compute the wavelength solution in fiber~5 using the observed etalon spectrum and the frozen etalon parameters. This wavelength solution is then transferred to the three remaining LFC fibers. The frequencies of the LFC lines are known a priori and are practically invariant. Measuring their apparent positions or determining their apparent RV offsets through cross-correlation based on the etalon wavelength solution provides thus a direct measure of changes in the etalon wavelength solution and hence characterizes the long-term behavior of the etalon. Because the LFC data are too noisy to be analyzed line by line, we limit ourselves to order-by-order measurements using cross-correlation techniques.

\subsection{Tracking the Etalon with the LFC}\label{subsec:extracting_etalon_RVs}

\begin{figure*}
    \centering
    \includegraphics[width=\textwidth]{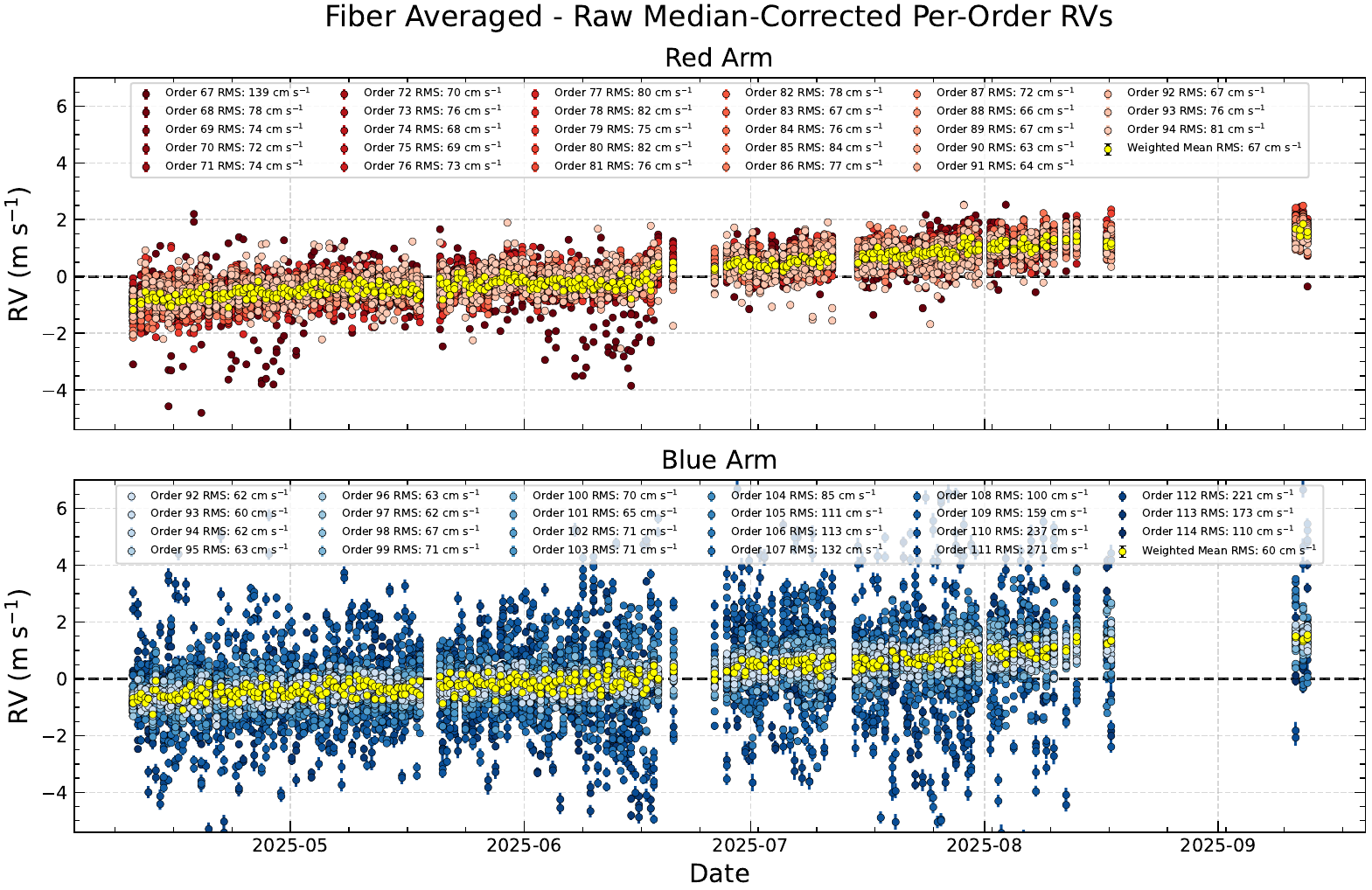}
    \caption{Fiber-averaged RVs of each spectral order, tracing the drift of the etalon relative to the LFC between April and September 2025. The top and bottom panels show the red and blue arms, respectively. Each point is the RV of one exposure in a single order, after subtracting the median RV of that order and averaging over fibers~2, 3, and 4 with inverse-variance weights based on the photon-noise RV uncertainties; different shades of red and blue distinguish the orders. Yellow points show the inverse-variance weighted mean over all orders for each exposure, with error bars showing its photon-noise uncertainty.}
    \label{fig:Raw_etalon_RV}
\end{figure*}

As discussed in Section~\ref{sec:LFC-problems}, the MAROON-X LFC exhibits significant short-timescale variability, primarily arising from intensity variations of the comb lines and the background that affect the centroiding precision of individual comb lines. To ensure a homogeneous analysis of all 440 blue- and red-arm DLLLE exposures, we first fit the individual comb-line peaks in each exposure. We then identified a set of comb lines occurring in all exposures within each spectral order by matching line centroids within a tolerance of 5 pixels, accounting for any cumulative shift in the pixel position between exposures over timescales of months, while avoiding confusing neighboring lines. Any comb line missing from even a single exposure was discarded from all exposures, leaving only lines that were consistently detected throughout the dataset. Finally, using Equation~\ref{eq:lfc} together with the known mode numbers of these common lines, we assigned each line its corresponding wavelength. This procedure produced a binary mask containing the common, uniquely identified comb lines for each spectral order and science fiber.

To account for the possibility that comb lines cross bad pixels as the spectrum shifts over time on the detector, we constructed a bad-pixel mask by co-adding the LFC spectra from all exposures and identifying detector pixels containing NaNs or zeros in any exposure. We then identified comb lines that could encounter bad pixels or move outside the detector boundaries over the full range of trial velocity shifts using three complementary methods: (1) we shifted each comb line by the trial lag velocities using the etalon-calibrated LFC spectrum and computed its corresponding detector-pixel position; (2) we converted the lag velocities directly into pixel shifts using a fixed dispersion measured from a reference spectrum; and (3) we shifted each comb line by 10 pixels in either direction from its nominal position. We additionally adopted a 1-pixel tolerance for methods (1) and (2), flagging any line whose shifted position fell within $\pm 1$ pixel of a bad pixel. The union of lines flagged by these methods, including those that either coincided with bad pixels or moved outside the detector range, was then excluded from the binary masks. After excluding the outlier orders identified in Section~\ref{subsec:drift_calc}, this procedure leaves 256--336 usable lines per order in the red arm and 337--388 in the blue arm.

To measure the etalon drift, we first calibrated the blaze-corrected LFC spectra in each science fiber using the etalon-based wavelength solution in the same way science exposures are processed (see Section \ref{sec:observations}). We then cross-correlated the etalon-calibrated LFC spectrum with a theoretical comb-line mask constructed from the expected wavelengths of the identified comb modes. The cross-correlation function (CCF) was evaluated over a uniform velocity grid spanning $-5$ to $+5$~km\,s$^{-1}$ with 2,001 lag points (a step of 5~m\,s$^{-1}$), providing sufficient sampling of the CCF while maintaining reasonable computational cost.

Each comb line was assigned a weight based on its signal-to-noise ratio (SNR), estimated from the observed (box-extracted) counts at its corresponding detector position. The resulting weights were normalized, and comb lines whose SNR in the blaze-corrected spectrum deviated by more than $3\sigma$ from the median were assigned a weight equal to $10^{-4}$ times the smallest normalized weight among the retained lines. The complete weight distribution was then re-normalized before computing the CCF. This approach preserves all identified comb lines while strongly suppressing the contribution of lines with anomalous SNRs, which are more susceptible to centroid biases from the variable LFC background, thereby reducing their impact on the measured etalon drift.

The formal uncertainty of the CCF at each trial lag is obtained by propagating the uncertainties of the spectral samples contributing to the mask-weighted sum. At the Doppler-shifted wavelength of each mask line, the per-sample noise is calculated as the quadrature sum of photon noise and detector read noise. The photon noise is estimated from the observed (box-extracted) counts after conversion from detector units (DN) to electrons using the detector gain (2.74 $e^-$/DN for the red CCD and 2.72 $e^-$/DN for the blue CCD); negative flux values are set to zero when computing the Poisson term. The read-noise variance per detector pixel (1.63 DN$^2$ for the red CCD and 1.14 DN$^2$ for the blue CCD) is multiplied by the 20 detector rows summed by the box extraction, and converted to electrons before being combined in quadrature with the photon noise. The resulting per-sample uncertainties are then converted back to DN, divided by the blaze, and propagated through the intensity-weighted CCF,

\begin{equation}
    \sigma_{\mathrm{CCF}} = \sqrt{\sum_i (w_i \sigma_i)^2}
\end{equation}

where \(w_i\) is the intensity weight of mask line \(i\) and \(\sigma_i\) is the corresponding uncertainty of the blaze-corrected spectrum. This propagation assumes that the noise in the spectral samples contributing to the CCF is statistically independent.

Finally, we determine the net RV shift, i.e., the shift in line positions in velocity space, of each exposure, fiber, and spectral order by fitting the CCF with a model based on the MAROON-X instrumental profile (IP). The IP is modeled as a rectangular profile with half-width $w$, with the rising and falling edges smoothed by Gaussians with widths $\sigma_1$ and $\sigma_2$, respectively. The resulting profile is numerically expressed as the sum of two error functions. We additionally include a linear term to account for any residual slope in the CCF baseline. The complete model is therefore:
\begin{equation}\label{eq:IP}
\begin{split}
f(x) = mx+b+\frac{A}{2}\Big[&\operatorname{erf}\!\left(\frac{x-(c-w)}{\sigma_1}\right) \\
+\;&\operatorname{erf}\!\left(\frac{(c+w)-x}{\sigma_2}\right)\Big],
\end{split}
\end{equation}
where $m$ and $b$ describe the linear baseline, $A$ is the IP amplitude, $w$ is the half-width of the rectangular component, $c$ is its center, and $\sigma_1$ and $\sigma_2$ characterize the widths of the rising and falling edges, respectively. We take the fitted center $c$ as the net RV shift for the given spectral order, fiber, and exposure.

We perform these fits using \texttt{lmfit} \citep{matt_newville_2023_8145703}, which provides a flexible interface for nonlinear least-squares minimization and allows parameter bounds to be incorporated directly into the fit. Each CCF is fit using the Levenberg--Marquardt algorithm (\texttt{leastsq}, based on MINPACK), with the individual CCF points weighted by the inverse of their formal uncertainties $\sigma_{\mathrm{CCF}}$. Since neighboring lags of the CCF are computed from the same detector pixels, they are strongly correlated, and the standard error of $c$ estimated from the parameter covariance matrix depends on the lag sampling rather than on the photon noise alone. We therefore obtain the RV uncertainty by linearly propagating the per-pixel noise $\sigma_j$ of the blaze-corrected spectrum through the CCF and the fit to the fitted center,
\begin{equation}
    \sigma_c^2 = \sum_j \sigma_j^2 \left(\frac{\partial c}{\partial F_j}\right)^2,
\end{equation}
where the sum runs over all detector pixels $j$ contributing to the CCF, and $\partial c/\partial F_j$ is the change of the fitted center with the blaze-corrected flux $F_j$ in pixel $j$.

The residuals from the initial IP fits to the CCF show a clear systematic structure that remains consistent across the full time series for a given echelle order and fiber, while its overall amplitude varies between exposures. This persistence in the CCF residuals likely indicates that the IP model given by Equation~\ref{eq:IP} does not fully capture the complexity of the true, average IP of an order and thus of the observed CCF. To account for this persistent structure, we simultaneously fit the IP and a residual template. We first normalize the residuals from individual exposures by their respective root-mean-square (RMS) values and average them to construct a residual template for each order and fiber. During the subsequent CCF fitting, we include this order-specific template as an additional component to the IP, with a free amplitude parameter for each exposure. We adopt the fitted centers from these fits as our final RV measurements, and compute their uncertainties as described above while treating the template as a fixed shape. 

The time series from individual orders exhibit relative offsets, likely arising from differences in the zero points and the shape of the CCF between orders. These offsets do not affect the measurement of the etalon drift because the relevant quantity is the change in RV shift between exposures within a given order. We therefore subtract the median RV from each order before combining them. Figure~\ref{fig:Raw_etalon_RV} shows the median-corrected, order-by-order RV shifts in both arms, averaged over fibers~2, 3, and~4, along with their inverse-variance weighted mean and its uncertainty.

\begin{figure}
    \centering
    \includegraphics[width=\columnwidth]{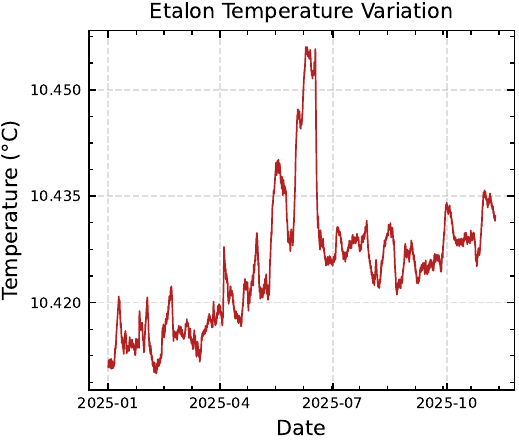}
    \caption{Etalon temperature as a function of time in 2025.}
    \label{fig:EtlonBBTemp}
\end{figure}

\begin{figure}
    \centering
    \includegraphics[width=\columnwidth]{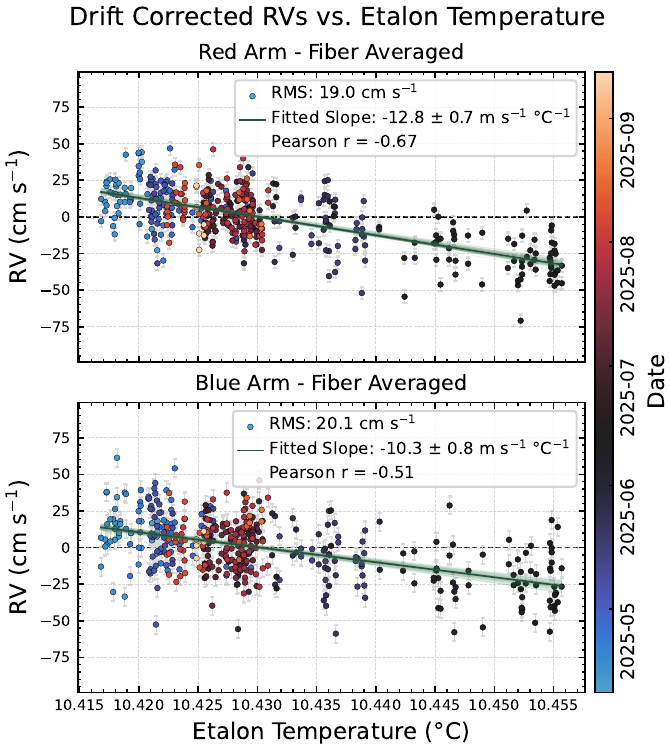}
    \caption{Correlation between the drift-corrected RVs and the etalon temperature. The RVs are obtained by subtracting the fitted linear drift and averaging over all orders and over fibers~2, 3, and 4, with each point weighted by its jitter-inflated uncertainty. The top and bottom panels show the red and blue arms, respectively. Individual RVs have been color-coded as per their observation date. Dark error bars show the photon-noise uncertainties (not visible since smaller than the point size) and pale error bars the uncertainties including the fitted jitter. The dark green line shows the median of the posterior of a linear fit, and the light green lines show random posterior draws.}
    \label{fig:Temp_vs_WMRes}
\end{figure}

\subsection{Extracting the Rate of Etalon Drift}\label{subsec:drift_calc}

The RV time series across all fibers and orders exhibit an approximately linear trend to first order. This is physically expected, as the bulk achromatic drift of the etalon is primarily driven by the long-term shrinkage of its Zerodur spacer. Over the relatively short time baseline considered here, the shrinkage is expected to produce an approximately linear change in the etalon scale \citep{1985Metro..21...49B}.

Although some orders exhibit deviations from a linear trend, such as a steeper rise at the beginning of the dataset or a more gradual increase (see Figure~\ref{fig:Order-v-Fiber-Final-Models} and Section~\ref{sec:discussion}), we adopt a linear model for all orders. This provides a consistent framework for measuring the overall drift rate while avoiding over-interpretation of order-dependent structure that may arise from additional instrumental effects. For instance, in the reddest orders, the etalon spectra exhibit a pronounced fringing pattern, while in the bluest orders, both the LFC and etalon approach the low-SNR regime, making the measurements more susceptible to noise and systematic biases. We therefore focus on the linear component of the RV evolution to characterize the overall rate of etalon drift.

\begin{figure}
    \centering
    \includegraphics[width=\columnwidth]{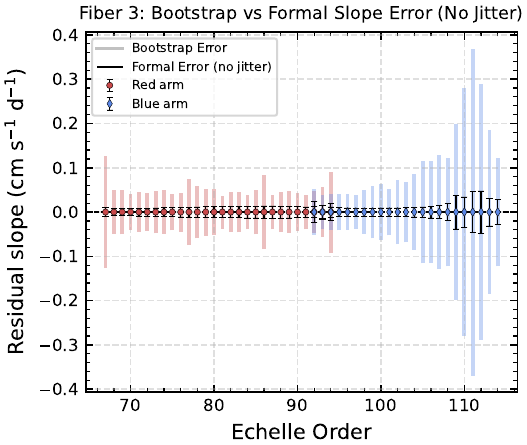}
    \caption{Residual slopes for each echelle order of fiber~3 from fits of the final decorrelation model (Equation~\ref{eq:decorrelation_model}) without a jitter term. Circles denote the red arm and diamonds the blue arm. The black error bars are the formal slope uncertainties derived from the photon-noise RV uncertainties, and the pale thick bars show the standard deviation of the slopes from 100,000 bootstrap realizations of the residuals, generated by resampling with replacement.}
    \label{fig:Bootstrap_Errors}
\end{figure}

\begin{figure*}
    \centering
    \includegraphics[width=\textwidth]{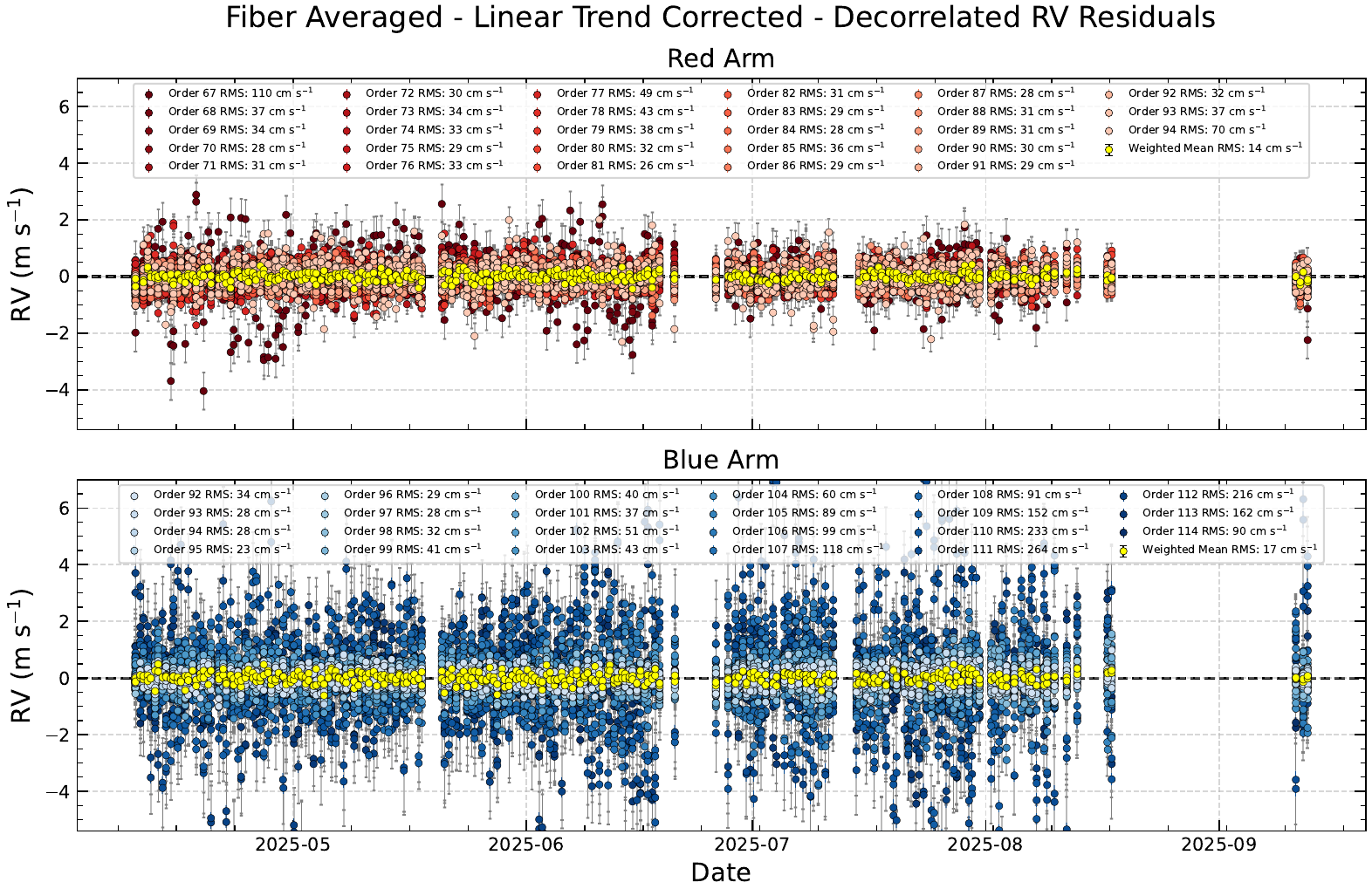}
    \caption{Per-order residual RVs after subtracting the final model (Equation~\ref{eq:decorrelation_model}), i.e., the linear drift and the linear dependence on the etalon temperature, averaged over fibers~2, 3, and 4. The top and bottom panels show the red and blue arms, respectively. The color scheme follows Figure~\ref{fig:Raw_etalon_RV}. Colored error bars show the photon-noise uncertainties and gray bars denote the jitter-inflated errors. Yellow points show the weighted mean over all orders and fibers, for each exposure, with each order weighted by the inverse square of its jitter-inflated uncertainty.}
    \label{fig:Residual_etalon_RV}
\end{figure*}

We remove outliers in the RV time series shown in Figure~\ref{fig:Raw_etalon_RV} independently for each order, fiber, and arm, relative to a fast maximum-likelihood fit of the same model used for the final fits (Equation~\ref{eq:decorrelation_model}). A point is flagged as an outlier if it deviates from the model by more than $4\sigma$, where $\sigma$ is its total uncertainty including the fitted jitter. In addition, an entire exposure is removed from all orders if the median of its normalized residuals over all orders deviates by more than four times their robust standard deviation across exposures. This procedure is iterated until the set of flagged points no longer changes.

After fitting the linear trend, the residuals show a clear correlation with the etalon temperature. Figure~\ref{fig:EtlonBBTemp} shows the etalon temperature throughout 2025. The largest temperature excursion, occurring around mid-June, was caused by a malfunctioning control valve in a cooling loop that stabilizes the temperature of the Pier Lab, the room that houses both the LFC and the walk-in enclosure of the spectrograph. The walk-in enclosure has its own temperature control system that keeps the air temperature stable to a few mK. The etalon is co-located with the spectrograph, but mounted inside a vacuum vessel that is actively temperature-controlled on its outside. Small differences in air-, floor-, and wall-temperature of the enclosure affect the etalon differently than the spectrograph, leading to the $\approx$30~mK temperature excursion of the etalon. Figure~\ref{fig:Temp_vs_WMRes} shows the RVs corrected for the fitted linear drift of our final model (Equation~\ref{eq:decorrelation_model}), averaged over orders and fibers, as a function of the etalon temperature, which shows a strong anticorrelation (Pearson coefficients of $-0.67$ and $-0.51$ in the red and blue arms, respectively).

\begin{figure*}
    \centering
    \includegraphics[width=\textwidth]{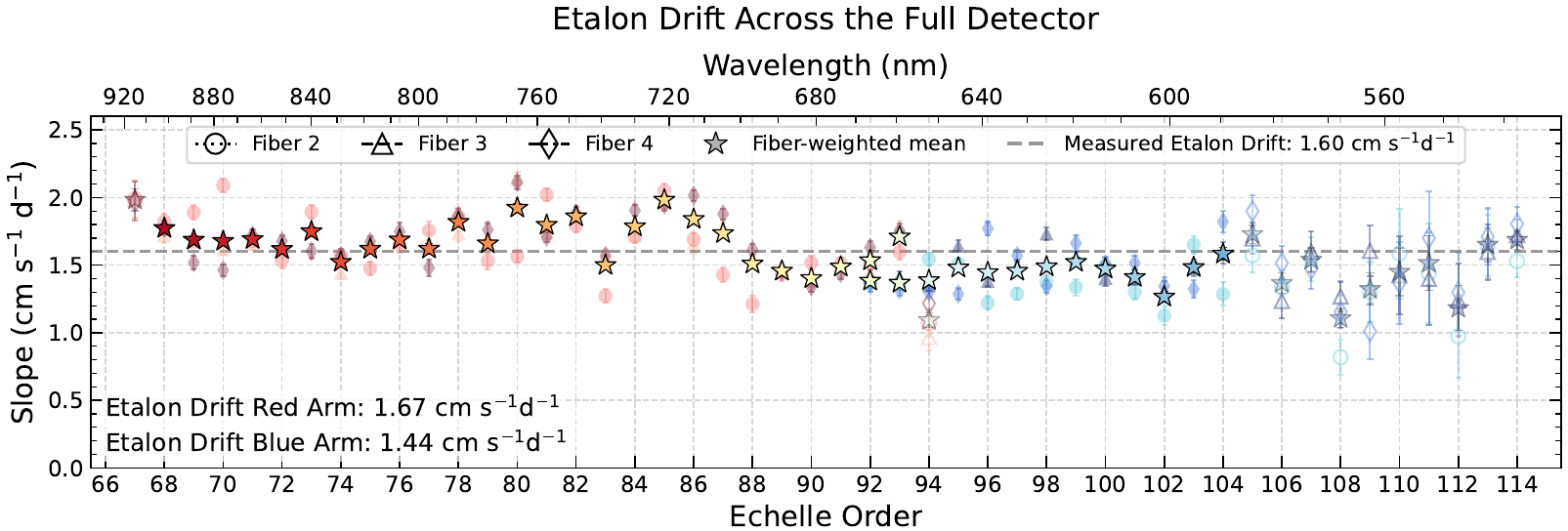}
    \caption{Drift rate of the etalon for each spectral order, shown separately for fibers 2 (circles), 3 (triangles), and 4 (diamonds), with red and blue symbols for the red and blue arms. Stars show the inverse-variance weighted mean over the three fibers for each order, colored by spectral order. Open markers and faded stars denote the orders excluded from the analysis (Section~\ref{subsec:drift_calc}). The dashed line marks the weighted mean drift rate over the good orders and fibers of both arms, and the weighted means of the individual arms are given in the panel. Error bars denote the 1$\sigma$ uncertainty on each order's fitted slope.}
    \label{fig:etalon_Drift}
\end{figure*}

%We also performed additional tests to assess correlations between the RVs and other ancillary telemetry, including ambient pressure and humidity. Across the full detector range, changes in pressure and humidity produce a dependence of only approximately $\sim1$~cm\,s$^{-1}$ per mbar and per \%RH, respectively. This dependence is substantially smaller than the temperature-related variation over the timescales considered here. In addition, both telemetry measurements are partially degenerate with the etalon breadboard temperature. 

We therefore adopt a final model that simultaneously fits the linear drift and a decorrelation term with the normalized etalon temperature: 

\begin{equation}
    \mathrm{RV}(t) = m\,(t - t_0) + b + c \, \hat{T}_{\mathrm{E}}(t)
    \label{eq:decorrelation_model}
\end{equation}

where $m$ is the linear drift rate, $t_0$ is the timestamp of the first observation in the baseline, and $b$ is the intercept. The coefficient $c$ describes the linear dependence of the RVs on the normalized etalon temperature $\hat{T}_{\mathrm{E}}$, defined as
\begin{equation}
    \hat{T}_{\mathrm{E}}(t) = \frac{T_{\mathrm{E}}(t) - \langle T_{\mathrm{E}} \rangle}{\sigma_{T_{\mathrm{E}}}}
    \label{eq:normalized_bbtemp}
\end{equation}

Here $T_{\mathrm{E}}(t)$ is the raw etalon temperature (binned to 30-minute cadence) interpolated onto the RV observation times, and $\langle T_{\mathrm{E}} \rangle$ and $\sigma_{T_{\mathrm{E}}}$ are its mean and standard deviation at these times, so that $c/\sigma_{T_{\mathrm{E}}}$ gives the temperature coefficient in m\,s$^{-1}$\,$^\circ$C$^{-1}$. We also include an additional white-noise (jitter) term $\sigma_{\mathrm{jit}}$, added in quadrature to the RV uncertainties $\sigma_{\mathrm{RV}}$ (see below). We used \texttt{dynesty} \citep{2020MNRAS.493.3132S} to perform nested sampling with uniform priors on $m$, $b$, $c$, and $\sigma_{\mathrm{jit}}$ for the final fits of each order and fiber.

Because of the simplicity of the adopted model for the etalon drift, some unmodeled systematics may remain in the fits. To assess whether the formal uncertainties of the fitted slopes are realistic, we performed a bootstrap analysis for fiber 3, which has the highest SNR of the three science fibers. We first refit each order with the model of Equation~\ref{eq:decorrelation_model} without the jitter term, weighting each point by the inverse variance of its photon-noise RV uncertainty. For each bootstrap realization, we randomly resampled the residuals of these fits, along with their corresponding observation times and photon-noise uncertainties, with replacement, using the same number of points as in the original dataset. We then performed a weighted least-squares linear fit to each realization to measure any residual slope, with the same weights. We repeated this procedure 100,000 times to construct the distribution of bootstrap slopes, whose standard deviation provides an estimate of the uncertainty on the fitted slope that is based on the actual scatter of the residuals. Figure~\ref{fig:Bootstrap_Errors} compares this bootstrap uncertainty with the formal slope uncertainty of each fit. The bootstrap uncertainties exceed the formal ones in every order, by a median factor of 4.2 in the red arm and 6.0 in the blue arm, indicating that the photon-noise RV uncertainties underestimate the point-to-point scatter in the residuals. We therefore included an additional white-noise jitter term, added in quadrature to the photon-noise RV uncertainties, as a free parameter in the final decorrelation model (Equation~\ref{eq:decorrelation_model}).

The sensor measuring the etalon temperature is a few inches away from the etalon cell, and the etalon optics themselves are soft-mounted inside the cell and not in good thermal contact with the cell. All this creates a lag between the temperature of the etalon optics and the measured value. We test for such effects by introducing a lag term with a uniform prior, $\mathcal{U}[-1,1]$~d, into our final model. We refit the red-arm RVs of fiber~3, averaged over all orders with inverse-variance weights, linearly interpolating the etalon temperature series to the RV observation times after shifting each epoch by the trial lag. We use the sensor data at its native $\sim$2~s cadence to retain sensitivity to sub-hour lags. The posterior lag is $4.88\pm7.08$~hr, with zero lag within $1\sigma$ of the posterior. Moreover, the marginal evidence favors the simpler no-lag model, with $\Delta\ln Z\approx-1.6$, and the inclusion of the lag term does not improve the final residual RMS. We therefore find no evidence that a lag term is warranted and do not include one in our final model.

Finally, the fitted slopes, their uncertainties, and the residuals exhibit anomalous behavior in a few orders compared to their neighbors. Given the instrument optics, the fitted drift rates and the residual scatter are expected to vary smoothly with spectral order. To consistently identify outlying orders, we applied an iterative, residual-based criterion: an order is flagged if the RMS of its residuals exceeds twice the median RMS across all fibers and orders in the corresponding arm in at least one of the three fibers. After identifying the outliers, the arm-specific median RMS is recomputed using the remaining orders, and the threshold is reapplied to identify additional outliers. The procedure identifies orders 67 and 94 in the red arm and orders 105--114 in the blue arm as outliers.

\begin{figure*}
    \centering
    \includegraphics[width=\textwidth]{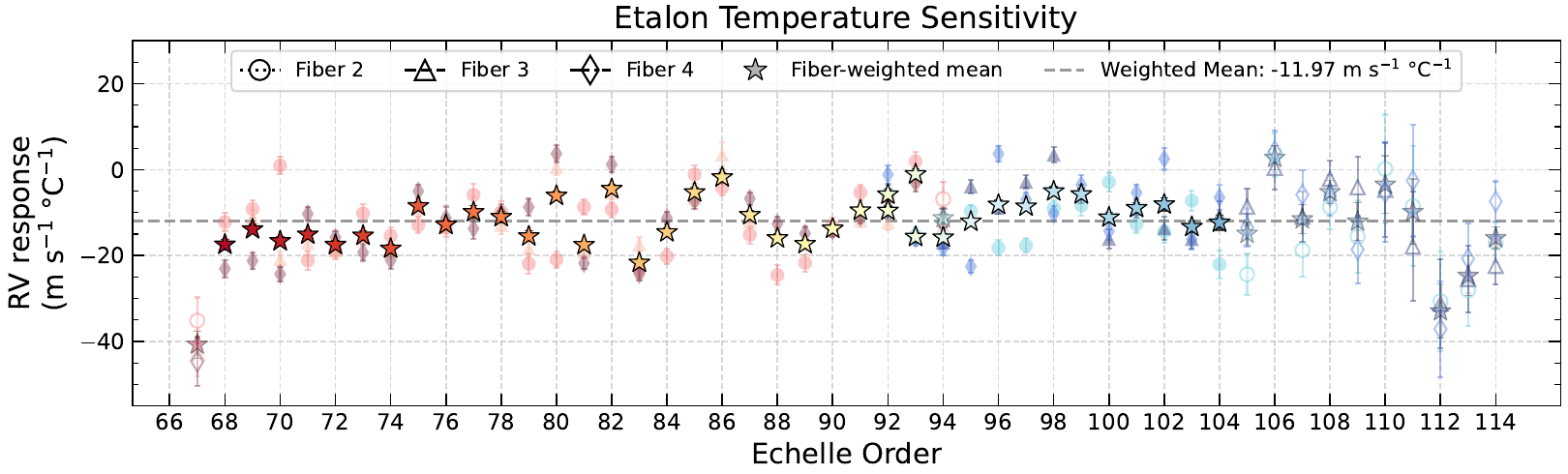}
    \caption{Effect of etalon temperature variations on RVs as a function of spectral order for fibers 2 (circles), 3 (triangles), and 4 (diamonds). The open markers denote the orders excluded from the analysis. The dashed gray line indicates the weighted-mean sensitivity of $-11.97~\mathrm{m\,s^{-1}\,^{\circ}C^{-1}}$ across all orders and fibers. Error bars represent the $1\sigma$ uncertainty of each per-order, per-fiber measurement.}
    \label{fig:BBTemp_Coeffs}
\end{figure*}

The residual RVs from our final model, averaged over fibers~2, 3, and~4, are shown in Figure~\ref{fig:Residual_etalon_RV}. The resulting etalon drift rate as a function of spectral order for the red and blue arms is shown in Figure~\ref{fig:etalon_Drift}, while the corresponding sensitivity to etalon temperature is shown in Figure~\ref{fig:BBTemp_Coeffs}.

\section{Theoretical Modeling of the MAROON-X etalon}\label{sec:theory}

\subsection{The Bulk Etalon Drift}\label{subsec:bulk_drift}

The MAROON-X etalon uses a Zerodur spacer, a glass-ceramic material with an extremely low coefficient of thermal expansion. Zerodur consists of crystalline and glassy phases, with the crystalline phase having a higher density and smaller specific volume. During ceramization, the material is predominantly converted to the crystalline phase. Upon cooling, crystal-forming species remaining in the glassy phase become supersaturated relative to their equilibrium concentration at room temperature and subsequently diffuse into the surrounding crystallites. This gradual conversion of glassy material into the denser crystalline phase produces a slow contraction of the Zerodur spacer \citep{1987Metro..23..145B}. Such contraction is therefore expected to contribute to the long-term drift of the MAROON-X etalon \citep{2017JATIS...3b5003S, 2025AJ....169..253B}.

\citet{1987Metro..23..145B} modeled the long-term contraction of Zerodur as a diffusion process. In this framework, the absolute contraction of a sample of initial length $l$ is given by

\begin{equation}\label{eq:shrinkage}
    v(t) = v_{K}\left[1-f(\tau)\right], \qquad \tau = \frac{t}{t_{K}},
\end{equation}

where $v(t)$ is the contraction at time $t$, $v_K$ is the asymptotic total contraction, and $t_K$ is the characteristic timescale of the diffusion process. \citet{1987Metro..23..145B} considered six variants of this model, which differ in the assumed size distribution of the glassy regions. For the preferred fixed-radius model (in which all glassy regions have the same radius), the dimensionless time-dependent function is

\begin{equation}\label{eq:ftau}
    f(\tau) = \mathrm{erf}\left(\frac{1}{\sqrt{\tau}}\right)
    + \sqrt{\frac{\tau}{\pi}}
    \left[(1-2\tau)e^{-1/\tau}-3+2\tau\right].
\end{equation}

The time $t$ is measured from the onset of the diffusion process. Following \citet{1987Metro..23..145B}, we assume that diffusion begins when the material reaches room temperature after ceramization. For the MAROON-X spacer, we therefore define $T_{\mathrm{Fab}}$ as the time at which the spacer reached room temperature, giving

\begin{equation}\label{eq:tdef}
    t = t_{\mathrm{obs}} - T_{\mathrm{Fab}},
\end{equation}

where $t_{\mathrm{obs}}$ is the observation time. Since the contraction scales with the sample length, the relevant quantity for the etalon is the fractional contraction $v(t)/l$.

The effect of this contraction on the etalon wavelength scale follows from the Fabry--Pérot interference condition,

\begin{equation}\label{eq:etalon}
    m\lambda = 2nw\cos\theta,
\end{equation}

where $m$ is the interference order, $\lambda$ is the wavelength, $n$ is the refractive index, $w$ is the spacer thickness, and $\theta$ is the angle of incidence. Differentiating Equation~\ref{eq:etalon} while holding $m$, $n$, and $\theta$ fixed gives

\begin{equation}\label{eq:diff1}
    \frac{d\lambda}{\lambda} = \frac{dw}{w}.
\end{equation}

Using the Doppler relation $\Delta\lambda/\lambda = \Delta v/c$, the magnitude of the corresponding RV shift is therefore

\begin{equation}\label{eq:drift_to_shrinkage}
    \left|\Delta v(t)\right| = c\,\frac{v(t)}{l}.
\end{equation}

Substituting Equation~\ref{eq:shrinkage} gives the accumulated RV shift produced by Zerodur contraction,

\begin{equation}\label{eq:final_drift}
    \left|\Delta v(t)\right|
    = c\,\frac{v_K}{l}\left[1-f(\tau)\right],
    \qquad
    \tau = \frac{t_{\mathrm{obs}}-T_{\mathrm{Fab}}}{t_K}.
\end{equation}

Because we measure the etalon drift as a rate rather than an accumulated RV shift, we differentiate Equation~\ref{eq:final_drift} with respect to $t_{\mathrm{obs}}$ to obtain

\begin{equation}\label{eq:drift_rate}
    \frac{d\left|\Delta v(t)\right|}{dt_{\mathrm{obs}}}
    = -\frac{c\,v_K}{l\,t_K}f'(\tau).
\end{equation}

In practice, Equation~\ref{eq:drift_rate} is evaluated numerically via a central finite 
difference in $t_{\mathrm{obs}}$ with a step size of $0.5$~days.

The preferred fixed-radius model of \citet{1987Metro..23..145B} has
$v_K=(786\pm14)$~nm and $t_K=(9059\pm571)$~days, obtained from a joint fit to three $400$~mm Zerodur samples. This model provides the smallest residual among the six diffusion models considered and was recommended by \citet{1987Metro..23..145B} for material with a similar thermal history. The other five models provide comparably good fits and primarily differ in their characteristic timescales, with $t_K$ spanning approximately $1700$--$6100$~days. We therefore consider all six models when assessing the range of drift rates predicted by the diffusion model.

The fabrication date of the MAROON-X Zerodur spacer is not precisely documented. Based on procurement records indicating that the etalon was purchased in 2014, we adopt $T_{\mathrm{Fab}}\in[2009,2013]$ as our fiducial range, corresponding to an assumed fabrication date one to five years prior to purchase. To assess the sensitivity of our predictions to this assumption, we also consider the broader range $T_{\mathrm{Fab}}\in[2005,2015]$. We evaluate Equation~\ref{eq:drift_rate} for all six models, each at its reported $t_K$ and at $t_K\pm1\sigma$. Since \citet{1987Metro..23..145B} reports $v_K$ only for the fixed-radius model and a weighted mean over all six models ($863\pm8$~nm), we adopt $v_K=786$~nm for all models. Combining the six diffusion models, the three values of $t_K$ per model, and the fabrication times sampled in steps of 0.5~yr yields 378 theoretical drift-rate curves that capture the range of predictions from the Zerodur diffusion models.

\begin{figure}
    \centering
    \includegraphics[width=\columnwidth]{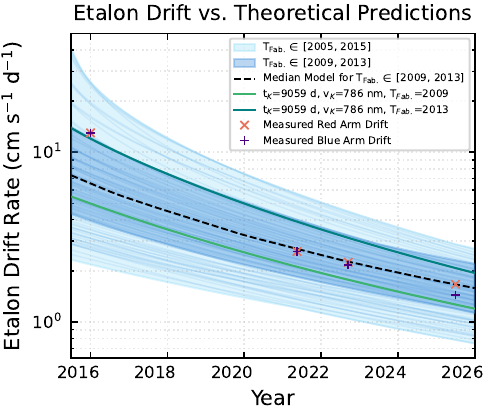}
    \caption{Measured long-term drift of the MAROON-X etalon (red crosses: red arm; indigo pluses: blue arm) compared with the Zerodur diffusion model of \citet{1987Metro..23..145B}. The 2016 measurement uses a Rubidium reference \citep{2017JATIS...3b5003S}, the middle two measurements use ThAr references \citep{2022SPIE12184E..1GS, 2025AJ....169..253B}, and the final measurement uses the LFC reference (this work). Shaded regions show the full prediction envelopes from all six diffusion models for the extended ($T_{\mathrm{Fab}}\in[2005,2015]$, light blue) and fiducial ($T_{\mathrm{Fab}}\in[2009,2013]$, dark blue) fabrication-date ranges. The black dashed curve shows the median prediction for the fiducial range, while solid curves show the preferred fixed-radius model at the two extremes of the fiducial range.}
    \label{fig:zerodur_drift}
\end{figure}

Figure~\ref{fig:zerodur_drift} compares these predictions with the measured long-term drift of the MAROON-X etalon. The light-blue shaded region shows the full envelope obtained from all six diffusion models and the extended $T_{\mathrm{Fab}}$ range, while the darker region shows the corresponding envelope restricted to the fiducial range $T_{\mathrm{Fab}} \in [2009, 2013]$. For comparison, we also show the preferred fixed-radius model evaluated at $T_{\mathrm{Fab}} = 2009$ and $2013$. All four drift measurements of the MAROON-X etalon lie within the predicted envelope, consistent with the expected contraction of its Zerodur spacer.

\begin{figure*}[t!]
    \centering
    \includegraphics[width=\textwidth]{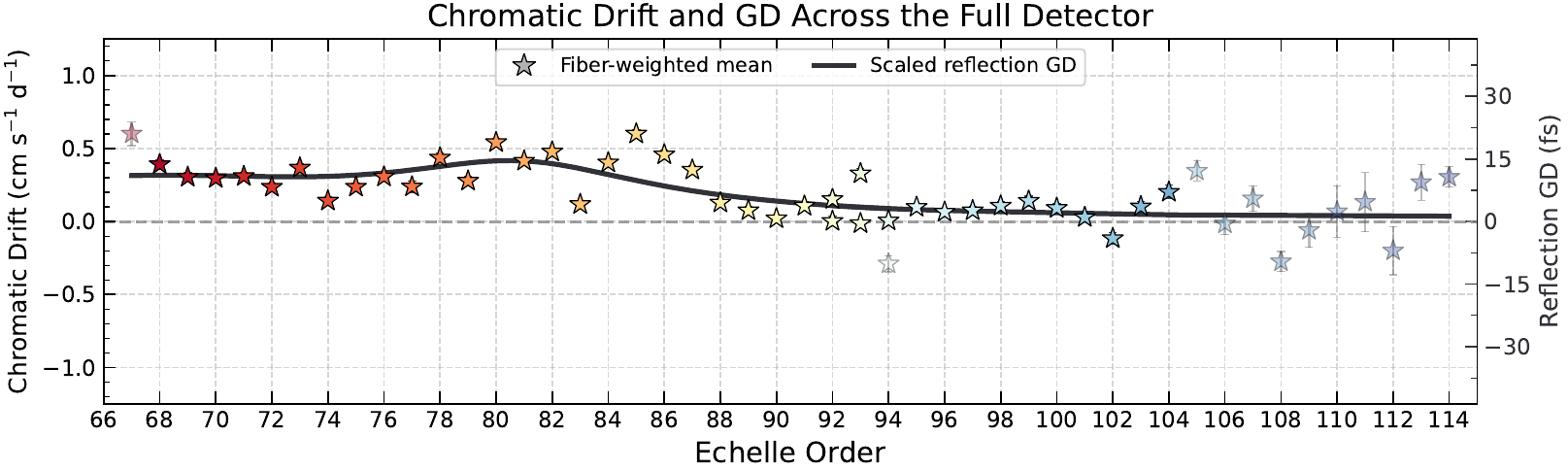}
    \caption{Partial, qualitative resemblance of simulated coating GD to LFC-referenced drift of each order for the MAROON-X etalon. The reflection group delay (GD) was calculated using PyEtalon. Fitted bulk drift offsets for each fiber are subtracted from each measurement.}
    \label{fig:chromatic_model}
\end{figure*}

\subsection{The Chromatic Etalon Drift}\label{subsec:Theory_Chromatic}

Changes in etalon mirror coatings have been proposed as a potential contributor to the observed chromatic drift of the etalon calibration systems of other EPRV instruments, such as HPF \citep{ref:Terrien2021}, NEID \citep{2025NatAs...9..589K}, and ESPRESSO \citep{2022A&A...664A.191S}. The MAROON-X etalon was built by SLS Optics (Isle of Man) and uses mirrors with dielectric coatings composed of Cryolite and ZnS layers applied by evaporation (so-called ``soft coatings''). SLS Optics’ proprietary design has a target average reflectivity of 94\% from 500 -- 900~nm. We developed an open-source Python module called PyEtalon\footnote{https://github.com/Stuermer/Pyetalon} to simulate the behavior of thin film coatings in etalons, and used it to model the reflection Group Delay (GD) of the MAROON-X etalon's coating stack. 

We validated the simulation output using manufacturer-provided total reflectivity and transmission Group Delay Dispersion (GDD) data from 500 -- 900~nm. Figure~\ref{fig:chromatic_model} shows the LFC-referenced measured chromatic drift for each order, averaged over the three fibers, with the bulk offset removed. It also shows the simulated GD for the MAROON-X mirror coatings on an axis scaled by a weighted least-squares fit to the amplitude of the measured chromatic drift. The changes to the reflection phase of an etalon mirror coating can be modeled as a combination of perturbations to individual layer thicknesses or their respective refractive index values. \citet{2025NatAs...9..589K} utilized a Transfer Matrix Method-based model to fit per-layer thickness changes to the outer layers of the dielectric coatings of the HPF and NEID etalons, showing that long-term changes in these magnetron-sputtered hard coatings present the most likely explanation for the observed chromatic drift. Stress relaxation is a plausible reason for structural changes in those coatings. 

In contrast, soft, porous coatings such as in the MAROON-X etalon and the ESPRESSO etalon \citep{2022A&A...664A.191S} should not suffer from this effect, but clearly exhibit chromatic drift, albeit at a lower amplitude. Putting the measured chromatic drift of the MAROON-X etalon in context with others, we find that the bulk drifts of the HPF, NEID, ESPRESSO, and MAROON-X etalons are very similar, with a magnitude in the range of 1 -- 3 cm\,s$^{-1}$\,d$^{-1}$, as expected given their spacers are of similar length and material. The ESPRESSO etalon shows a chromatic drift that is of similar magnitude to the bulk drift \citep{2022A&A...664A.191S}, while the MAROON-X etalon shows the smallest chromatic drift on record, representing only $<$40\% of the measured bulk drift. 
%In contrast, the magnitude of the chromatic drift is very different between those four. Etalons with hard coatings and a high number of coating layers, like HPF's, show a chromatic drift that is a factor of 2.5 higher than the bulk drift \citep{ref:Terrien2021}, while etalons with soft coatings appear to be better behaved.

Even at this low level, the chromatic drift of the MAROON-X etalon still appears to be caused by its mirror coatings. The static GD curve shown in Figure~\ref{fig:chromatic_model} is used as a spectral-shape comparison to indicate that changes to the coating stack are likely the cause of the observed MAROON-X chromatic drift. 

The local drift  of the etalon spectrum with temperature is a function of wavelength (see Figure~\ref{fig:BBTemp_Coeffs}). This motivates testing whether the mechanisms responsible for changes in the coating over long periods of time and by thermal response share a common origin. The underlying root cause is potentially a combination of multiple factors, which may include stress relaxation, water vapor absorption, differential thermal expansion, or aging of the coating layer (crystallization). Regardless of the underlying mechanism, the precise measurements of etalon drift enabled by the LFC provide broad spectral constraints which enable fitting thickness and refractive-index perturbations of multiple coating layers, without explicitly identifying their root cause mechanisms, or distinguishing between degenerate parameter solutions.

\section{HD\,3651 as a Testing Ground} \label{subsec:test-on-real-data}

HD\,3651 hosts a Saturn-mass planet on a highly eccentric orbit \citep{2003ApJ...590.1081F}. The planet's moderately long orbital period ($\sim$62\,d), along with its mass and high eccentricity, makes the orbit of any additional, short-period, hidden planets dynamically unstable \citep{2020AJ....160...67B}. This minimizes the sources of unknown RV jitter and makes HD\,3651 a useful target for testing different calibration techniques. 

MAROON-X routinely observes HD\,3651 as a standard calibrator star, providing us the opportunity to test the new calibration technique on its RV time series. For our analysis, we use 133 new observations taken between July 1, 2024 and September 17, 2025 along with the archival MAROON-X data on HD\,3651 published by \cite{2025AJ....169..253B}. The one-dimensional, wavelength-calibrated spectra were reduced using custom \texttt{Python3} software. To extract the RVs, we used a modified version of \texttt{serval} \citep{2018A&A...609A..12Z}, a least-squares template-matching algorithm that constructs the template from the observations themselves. 

For the combined dataset, the median per-pixel peak SNR is 1158 in the red arm and 838 in the blue arm, with median RV uncertainties of 0.35 and 0.19~m\,s$^{-1}$, respectively. To reduce the computational cost, we binned MAROON-X observations into 6-hour intervals, resulting in a total of 170 unique epochs in both the red and blue arms. Following \cite{2025AJ....169..253B}, we split the archival data into eight observing runs. We treat post-July 2024 data as a single observing run per arm. In addition to the MAROON-X data, we also use NEID \citep{2016SPIE.9908E..7HS} RVs of HD\,3651 obtained between September 3, 2024 and September 14, 2025, accessed via the NEID Archive (DRP version 1.5.3). These observations are contemporaneous with the MAROON-X data to which we apply the drift correction and provide an independent RV dataset for comparison.

To fit the planetary orbit, we use a modified version of \texttt{juliet} \citep{2019MNRAS.490.2262E}, a versatile tool built on \texttt{RadVel} \citep{2018PASP..130d4504F} that uses \texttt{dynesty} to estimate posteriors using nested sampling. The Keplerian orbit was parameterized using the orbital period $\mathrm{P}$, the RV semi-amplitude $\mathrm{K}$, the time of periastron passage $\mathrm{T_{0}}$, and the parameters $\mathrm{h} = \sqrt{\mathrm{e}}\text{sin}\omega$ and $\mathrm{k} = \sqrt{\mathrm{e}}\text{cos}\omega$, where $e$ is the eccentricity and $\omega$ is the argument of periastron.

The shrinking Zerodur spacer in the etalon manifests as a linear drift in the MAROON-X RVs \citep{2025AJ....169..253B}. To model the etalon effect in the RVs of HD\,3651 acquired post-July 2024, we fit a linear trend independently in both the red and blue arms. We use a normal prior $\mathcal{N}[1.67, 0.05]$ and $\mathcal{N}[1.44, 0.05]$ cm\,s$^{-1}$\,d$^{-1}$ for the red and the blue arms respectively. In addition to these drift parameters, we also fit for an offset $\gamma$ and a white-noise jitter term $\sigma$ per instrument. For the archival MAROON-X dataset, we follow \cite{2025AJ....169..253B} in assigning offset priors to each MAROON-X observing run, while for the new observations, we fit for a free offset. 

\begin{figure*}
    \centering
    \includegraphics[width=\textwidth]{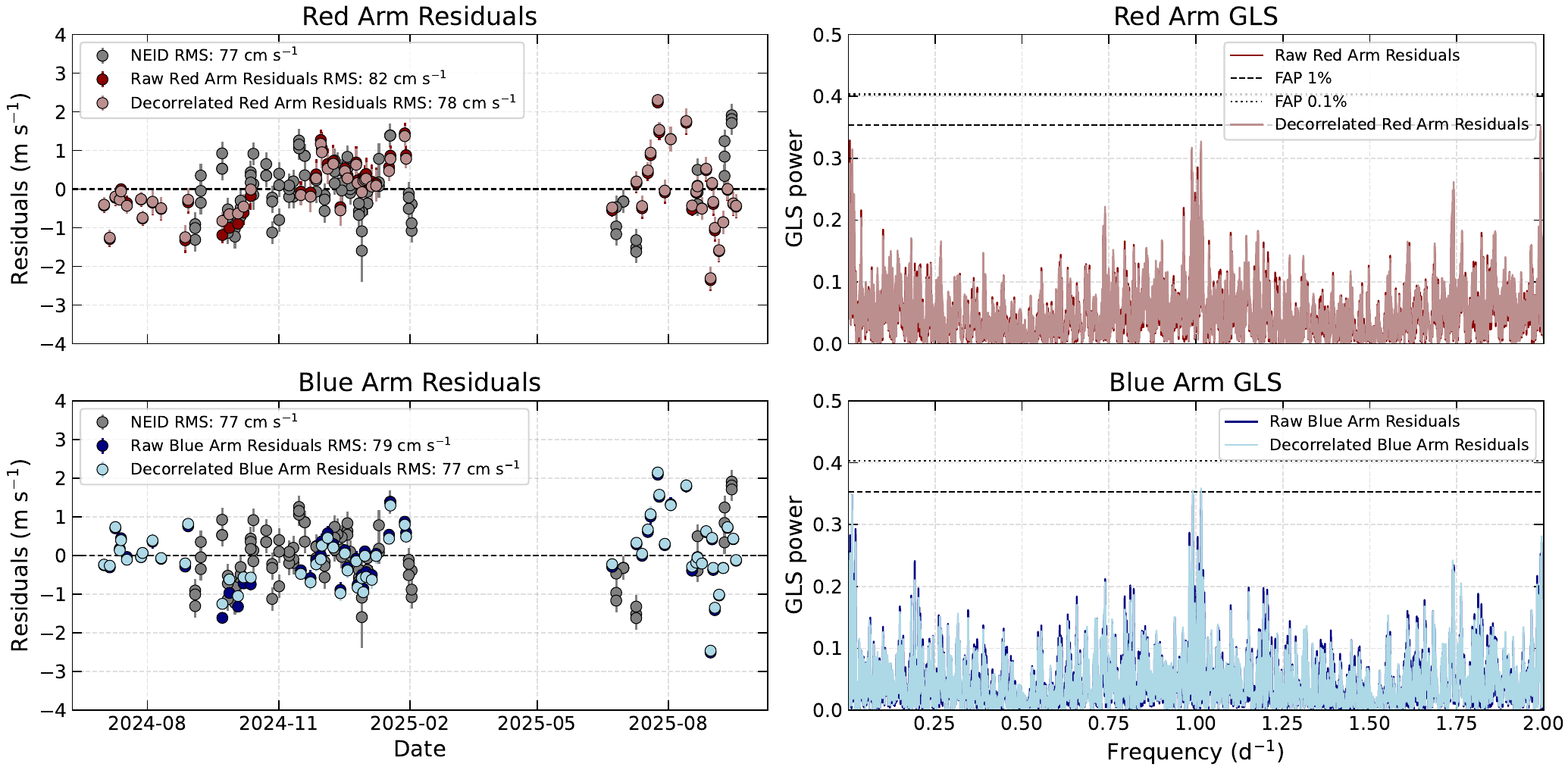}
    \caption{Results of the etalon bulk-drift and etalon temperature corrections applied to the RVs of HD\,3651. The left panels show the residual RVs after removing the contribution from HD\,3651\,b. The top-left panel shows the raw and temperature-decorrelated red-arm RVs in maroon and light red, respectively, while the bottom-left panel shows the corresponding blue-arm RVs in navy and light blue. The gray points show the residual NEID RVs. The right panels show the corresponding GLS periodograms for the raw and temperature-decorrelated MAROON-X RVs in each arm. The dashed and dotted gray lines indicate false-alarm probability levels of 1\% and 0.1\%, respectively. }
    \label{fig:HD3651_Correction}
\end{figure*}

Finally, we perform two sets of model fits: one using the original RVs and another using the decorrelated RVs. As shown in Figure~\ref{fig:Temp_vs_WMRes}, the RVs decrease with increasing etalon temperature. We therefore correct the observed RVs for this temperature dependence using

\begin{equation}
    \mathrm{RV_{True}} = \mathrm{RV_{Obs}} - C(T - T_{\mathrm{ref}}),
    \label{eq:decorr_RV}
\end{equation}

where $\mathrm{RV_{True}}$ is the decorrelated RV, $\mathrm{RV_{Obs}}$ is the observed RV, $C$ is the order-averaged etalon temperature sensitivity ($-11.97$~m\,s$^{-1}\,^{\circ}$C$^{-1}$), $T$ is the etalon temperature at the time of the RV observation, and $T_{\mathrm{ref}}$ is the reference temperature, calculated as the median etalon temperature measured during the corresponding MAROON-X observing run. The LFC-etalon data used to measure the temperature response span April 2025 to September 2025. We therefore restrict the decorrelation analysis to the RV dataset spanning July 2024 to September 2025, which provides the closest temporal coverage to the LFC-etalon measurements and captures the RV behavior over the same period. In early September 2024, a cooling system outage caused an anomalous increase in the MAROON-X etalon temperature. To account for this event, we exclude RV measurements obtained between September 1 and September 20, 2024, when the measurements were affected by the chiller failure. We then divide the remaining RV dataset into two segments, before and after the anomaly, and apply the temperature decorrelation independently to each segment. The temperature at each RV epoch is obtained by linearly interpolating the available 30-minute-cadence etalon temperature measurements. The correction is applied to the unbinned RV measurements. The priors and posterior distributions for the planetary and instrumental parameters of both model fits are summarized in Table~\ref{tab:posteriors} in Appendix~\ref{app:prior}. 

The left panels of Figure~\ref{fig:HD3651_Correction} show the final residuals for the original and temperature-decorrelated MAROON-X RVs, together with the residuals from NEID. The right panels show the corresponding generalized Lomb--Scargle periodograms \citep{2009A&A...496..577Z}, computed using PyAstronomy \citep{2019ascl.soft06010C}, for the two sets of MAROON-X residuals. With the LFC-based priors, the fitted etalon drift is $1.71 \pm 0.04$~cm\,s$^{-1}$\,d$^{-1}$ in the red arm and $1.49 \pm 0.04$~cm\,s$^{-1}$\,d$^{-1}$ in the blue arm, for both the original and temperature-decorrelated RVs. After correcting for the bulk etalon drift, the original MAROON-X residuals have RMS values of $82$ and $79$~cm\,s$^{-1}$ in the red and blue arms, respectively, comparable to the $77$~cm\,s$^{-1}$ RMS of the contemporaneous NEID residuals. Applying the temperature decorrelation further reduces the RMS by approximately $5\%$ in the red arm and $2.5\%$ in the blue arm. All five planetary parameters, along with instrumental drift and jitter for post-July 2024 RVs, are consistent between these two sets of fittings within $1\sigma$ (see Figure~\ref{fig:posterior_comp} in Appendix~\ref{app:prior}).

To test the sensitivity of the HD\,3651 results to the LFC-etalon drift priors, we repeated both fits using uniform priors of $\mathcal{U}[-5,+5]$\,cm\,s$^{-1}$\,d$^{-1}$ on the red and blue drift rates. For both the raw and temperature-decorrelated RVs, the five planetary parameters remain consistent within $0.3\sigma$, and the post-July 2024 jitter changes by at most $\sim$1\,cm\,s$^{-1}$. The resulting drift rates for the temperature-decorrelated RVs are $1.79\pm0.07$ and $1.58\pm0.06$~cm\,s$^{-1}$\,d$^{-1}$ for the red and blue arms, respectively. Despite being less precise, these independently recover a faster drift in the red arm, with a difference of $0.22\pm0.09$~cm\,s$^{-1}$\,d$^{-1}$, consistent with the LFC measurement of $0.23\pm0.04$~cm\,s$^{-1}$\,d$^{-1}$. To further investigate the small excess in the MAROON-X drift rates relative to the LFC values ($\sim$0.12--0.14~cm\,s$^{-1}$\,d$^{-1}$), we performed an additional fit using the LFC-etalon based drift priors for MAROON-X while allowing an independent linear trend in the NEID RVs. All other parameters remain consistent within $0.15\sigma$, and the fitted NEID slope of $0.09\pm0.07$~cm\,s$^{-1}$\,d$^{-1}$ is consistent with both zero and the excess MAROON-X drift. This suggests that the excess may partly reflect a slow trend common to both instruments rather than an error in the LFC drift rates, although the current observational baseline is insufficient to distinguish between these possibilities.

\section{Discussion} \label{sec:discussion}

\begin{figure*}
    \centering
    \includegraphics[width=\textwidth]{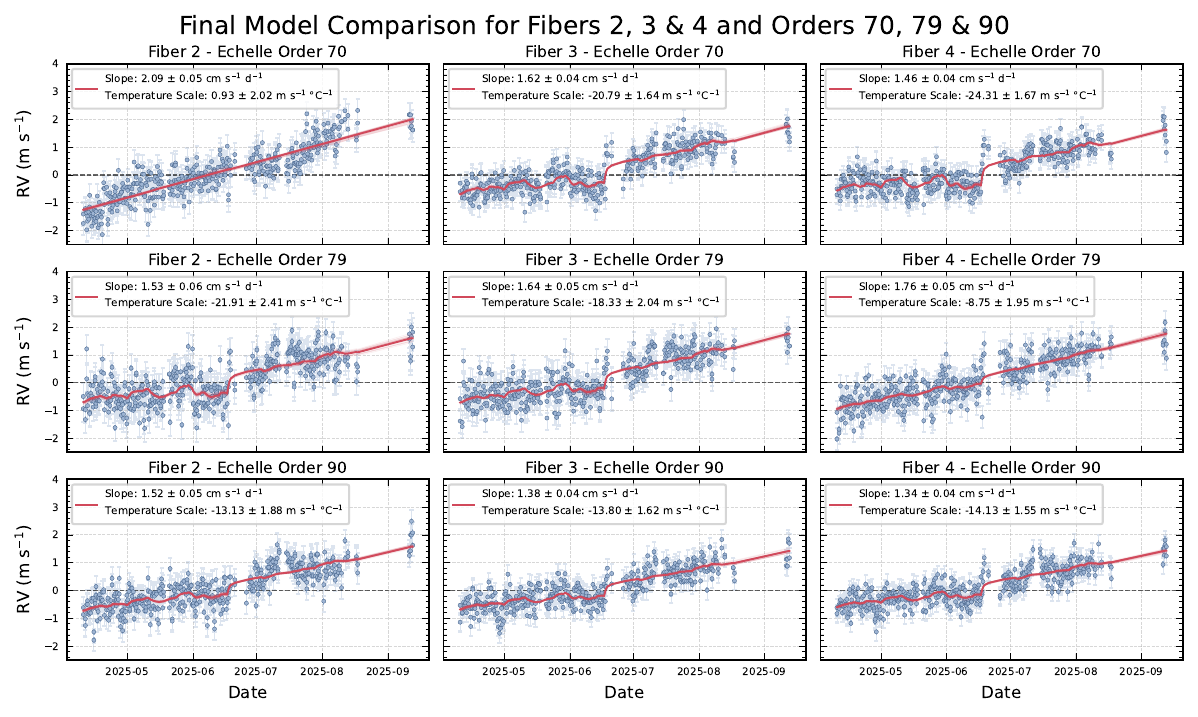}
    \caption{Fiber-wise comparison of the etalon-drift and etalon temperature decorrelation models for three representative spectral orders: 70, 79, and 90. The blue points show the raw RVs for each order and fiber. The red curves show the median fitted model, with a subset of posterior draws overplotted in a lighter shade.}
    \label{fig:Order-v-Fiber-Final-Models}
\end{figure*}

\subsection{Inter-Fiber Disagreement}\label{subsec:inter-fiber_disagreement}
By comparing LFC and etalon spectra obtained in the same exposures but in different fibers and treating the exposures analogous to science exposures, we have attempted to remove the spectrograph drift from the analysis. The success of this approach is dependent on the identical behavior of the science and calibration fibers inside the spectrograph and thus ultimately limited by non-common path errors.  

Potential sources of non-common path behavior are: (a) differential changes of optical aberrations at different slit positions, (b) differential drift of the fibers due to minute mechanical instabilities of the entrance slit plate, (c) temperature dependence of the light injection into the three science fibers at the pupil slicer.

In addition, time-variable differences in the light injection into the object fiber at the telescope can cause systematic RV offsets that, while largely negligible for stellar sources, can rise to the level of 20--30 cm\,s$^{-1}$ for calibration light sources \citep{ref:Das}.

At first order, we find that fiber~2 exhibits slightly lower precision in its fitted drift rates than fibers~3 and~4. Considering the good echelle orders only, the mean formal uncertainty on the fitted drift rate for fiber~2 is 0.054~cm\,s$^{-1}$\,d$^{-1}$ for the whole detector range, compared with 0.050~cm\,s$^{-1}$\,d$^{-1}$ for fiber~3 and 0.049~cm\,s$^{-1}$\,d$^{-1}$ for fiber~4. Fiber~2 also exhibits the largest order-to-order scatter in the fitted drift rate, at 0.24~cm\,s$^{-1}$\,d$^{-1}$, compared with 0.18 and 0.22~cm\,s$^{-1}$\,d$^{-1}$ for fibers~3 and~4, respectively.

These patterns are consistent with the geometry of the fiber arrangement at the entrance of the spectrograph. Of the three science fibers (fibers 2, 3, and 4), fiber~4 is positioned closest to fiber~5, the calibration fiber illuminated by the etalon, followed by fiber~3, with fiber~2 located farthest from fiber~5. Fiber~3 receives the highest flux from the pupil slicer and therefore provides the highest SNR, while fibers~2 and 4 receive roughly equal flux from the pupil slicer, at about 2/3 of the level of fiber~3. Fiber~2 thus receives lower flux and lies farthest from the etalon-illuminated fiber~5, resulting in the highest potential for non-common-path drifts. Fiber~4 also receives lower flux and is therefore similarly SNR-limited, but its closer proximity to fiber~5 yields somewhat better precision and lower RMS scatter than fiber~2. 

When comparing the drift measurements for the three science fibers in more detail, we notice a complex behavior where some fibers exhibit substantial order-to-order differences in the measured etalon drift rates. Excluding the outlier echelle orders and using fiber~3 as the reference for this comparison, the drift rates of fiber~2 and~4 differ from those of fiber~3 by up to 29\% (absolute differences of $\sim$0.01--0.58~cm\,s$^{-1}$\,d$^{-1}$) and up to 21\% ($\sim$0.01--0.35~cm\,s$^{-1}$\,d$^{-1}$), respectively, for different echelle orders in the red arm. In the blue arm, the corresponding differences are up to 21\% ($\sim$0.05--0.36~cm\,s$^{-1}$\,d$^{-1}$) for fiber~2 and up to 28\% ($\sim$0.03--0.39~cm\,s$^{-1}$\,d$^{-1}$) for fiber~4. 

Figure~\ref{fig:Order-v-Fiber-Final-Models} illustrates these fiber-dependent systematics for three representative orders (Orders~70, 79, and~90). At order~70, fiber~2 shows essentially no correlation with the etalon temperature (the RV jump associated with the mid-June etalon temperature anomaly is largely absent), with a nominal temperature coefficient of $0.93 \pm 2.02$~m\,s$^{-1}$\,$^\circ$C$^{-1}$, whereas fibers~3 and~4 show substantially stronger correlations, with coefficients of $-20.79 \pm 1.64$ and $-24.31 \pm 1.67$~m\,s$^{-1}$\,$^\circ$C$^{-1}$, respectively. Fiber~2 also yields a noticeably different slope from the other two fibers at this order. At order~79, the largest discrepancy instead occurs for fiber~4, which has a temperature coefficient of $-8.75 \pm 1.95$~m\,s$^{-1}$\,$^\circ$C$^{-1}$, compared with $-21.91 \pm 2.41$ and $-18.33 \pm 2.04$~m\,s$^{-1}$\,$^\circ$C$^{-1}$ for fibers~2 and~3, respectively. At order~90, the three fibers show closer agreement, with consistent temperature coefficients, although the fitted slope for fiber~2 is still higher than those of fibers~3 and ~4. Overall, the magnitude of the fiber-to-fiber differences varies from order to order, with no consistent pattern as to which fiber exhibits the largest discrepancy.

Increasing non-common path errors with distance from the simultaneous calibration fiber and flux differences stemming from the pupil slicer cannot fully explain the observed behavior. Instead, we suggest that correlations between the temperature response of critical subsystems play a role. The vacuum vessels of both the etalon and of the spectrograph, as well as the pupil slicer optics are all co-located inside a temperature-stabilized thermal enclosure. Some temperature fluctuations, particularly imparted by changes in the floor and wall temperatures of the enclosure, affect the three components slightly differently. It could thus be expected that different fibers show some level of differential temperature dependence. Still, the wavelength dependence of these differences should vary more smoothly than what we observe.

Since no single fiber provides a clean, systematic-free reference, we adopt the error-weighted mean of the measurements from fibers~2, 3, and~4 as our fiducial value, computed separately for each arm. This approach reduces the impact of fiber-specific systematics and provides a more robust estimate of the underlying etalon behavior.

\subsection{Temperature Response on Radial Velocities}\label{subsec:TempResponse}

At first order, the bulk etalon drift, caused primarily by the long-term contraction of the Zerodur spacer, is expected to be achromatic because the spacer contracts by the same fractional amount at all wavelengths. The fitted temperature coefficient should therefore be approximately constant across spectral orders and identical for each fiber. Nevertheless, Figure~\ref{fig:BBTemp_Coeffs} shows substantial order-to-order scatter, with scatter of 6.93, 6.30, and 7.97~m\,s$^{-1}$\,$^\circ$C$^{-1}$ for fibers~2, 3, and~4, respectively, after excluding the flagged echelle orders. These values are significantly larger than the formal uncertainties of individual order fits (1.4--3.3~m\,s$^{-1}$\,$^\circ$C$^{-1}$), indicating that the per-order formal uncertainties underestimate the observed scatter. Despite this, the order-averaged coefficients of the three fibers, each combining all 39 good orders across both arms, are mutually consistent, with error-weighted means of $-12.13\pm0.32$, $-12.00\pm0.29$, and $-11.80\pm0.29$~m\,s$^{-1}$\,$^\circ$C$^{-1}$ for fibers~2, 3, and~4, respectively.

We attribute this order-to-order scatter in the fitted temperature coefficients primarily to two effects. First, individual per-order fits are affected by fiber-dependent systematics. As discussed in Section~\ref{subsec:inter-fiber_disagreement}, the lower SNR of fibers~2 and~4, together with their differing coupling to fiber~5 due to their physical separation from the calibration fiber, can introduce additional scatter (see Figure~\ref{fig:Order-v-Fiber-Final-Models}). Second, temperature changes may affect the etalon coatings, whose optical response can vary with wavelength. Such effects would produce wavelength-dependent changes in the etalon response and could therefore contribute additional scatter in the fitted temperature coefficients. Given the current limitations of the LFC and the precision of these measurements, we cannot reliably isolate or correct for these effects. We therefore average over all fibers and orders to derive a single temperature coefficient for the full detector, treating the temperature response as achromatic. 

%As an independent check, we re-fit the etalon drift for each order and fiber while holding the temperature drift coefficient constant at its wavelength- and fiber-averaged value. With the temperature sensitivity fixed, the fitted etalon drift remains statistically unchanged across orders and fibers. However, the final residuals after linear-trend removal and temperature decorrelation are slightly higher for a small number of orders and fibers. 

A fiber-weighted mean over the full wavelength range yields a temperature coefficient of $-12.0 \pm 0.8$~m\,s$^{-1}$\,$^\circ$C$^{-1}$. In 2025, the etalon temperature exhibited a peak-to-peak variation of $\sim$0.04~${}^{\circ}$C, corresponding to an instrumental RV variation of $\sim$50~cm\,s$^{-1}$ peak-to-peak. This purely instrumental signal can mimic an astrophysical RV signature, making its correction essential for distinguishing instrumental systematics from genuine planetary signals, particularly for planets with small RV semi-amplitudes. The importance of this correction is demonstrated on the on-sky RV data for HD\,3651 in Section~\ref{subsec:test-on-real-data}.

\subsection{Is the Red Arm Actually Different from the Blue?}\label{subsec:significance}

\begin{figure}
    \centering
    \includegraphics[width=\columnwidth]{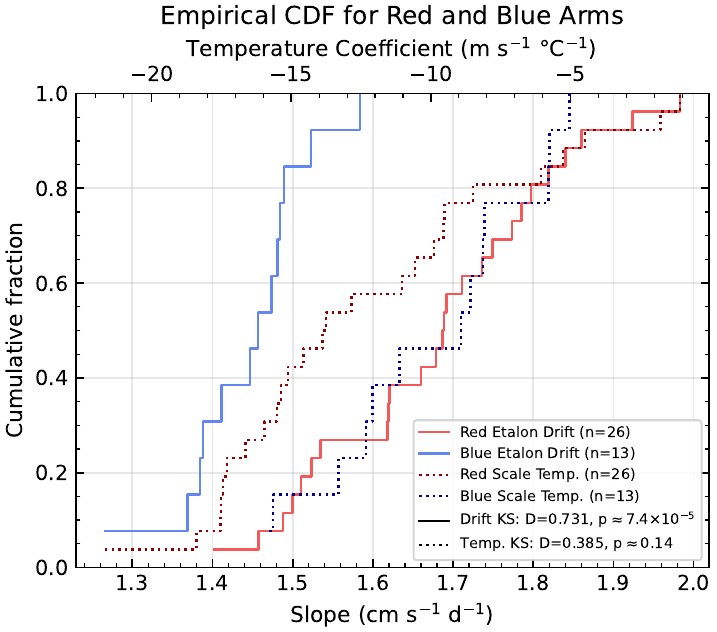}
    \caption{Cumulative distribution functions of the measured etalon drift (solid curves) and etalon temperature response (dotted curves) after averaging the three fibers for each order. Lighter shades of red and blue denote the etalon drift, while darker shades denote the etalon temperature response. For these distributions, the critical KS statistic at the 5\% significance level is $\mathrm{D_{crit}} = 0.461$, with sample sizes of $n_1=26$ for the red arm and $n_2=13$ for the blue arm.}
    \label{fig:KS_test}
\end{figure}

The fiber- and order-weighted mean etalon drift rates, after excluding the flagged orders, are $1.67\pm0.03$ and $1.44\pm0.02$~cm\,s$^{-1}$\,d$^{-1}$ for the red and blue arms, respectively. The corresponding arm-wise temperature coefficients are $-12.7\pm1.1$ and $-10.3\pm1.0$~m\,s$^{-1}$\,$^\circ$C$^{-1}$. As discussed in Sections~\ref{subsec:inter-fiber_disagreement} and~\ref{subsec:TempResponse}, the per-order fits used to derive these quantities are affected by both systematic effects and random noise. Consequently, the derived per-order errors do not adequately capture the observed scatter and may underestimate the uncertainty on the weighted mean. We therefore estimate the uncertainty on each weighted mean from the empirical scatter of the measurements, using the standard error of the mean, the sample standard deviation of the fiber-averaged per-order values divided by $\sqrt{N}$, where $N$ is the number of good orders (26 for the red arm and 13 for the blue arm).

The absolute difference in the etalon drift rates between the red and blue arms is $\Delta_{\rm drift}=0.233\pm0.037$~cm\,s$^{-1}$\,d$^{-1}$. This difference is significant at $>6\sigma$, indicating that the etalon drifts measurably faster over the spectral range of the red arm than the blue arm. In contrast, the absolute difference in the temperature-scale coefficients is $\Delta_{T}=2.36\pm1.46$~m\,s$^{-1}$\,$^\circ$C$^{-1}$. This difference has a significance of $<2\sigma$ and therefore does not provide statistically significant evidence for a difference between the two arms. 

As a complementary check, we perform a two-sample Kolmogorov--Smirnov (KS) test. The KS test compares the full empirical distributions of two samples without assuming that either distribution is Gaussian. After excluding outliers and averaging the three fibers of each echelle order, the red and blue arms contain $n_1=26$ and $n_2=13$ measurements, respectively, corresponding to a critical KS statistic of $D_{\rm crit}=0.461$ at the 5\% significance level. For the etalon drift rate, we obtain $D=0.731>D_{\rm crit}$ ($p<10^{-4}$), rejecting the null hypothesis that the two distributions are drawn from the same parent distribution. For the temperature-scale coefficient, we obtain $D=0.385<D_{\rm crit}$ ($p\approx0.14$), and therefore do not reject the null hypothesis. The results of these tests are presented in Figure~\ref{fig:KS_test}. The KS-test results are consistent with the mean-based comparison above: the red and blue arms exhibit statistically different etalon drift rates, while there is no statistically significant evidence for a difference in their temperature-scale coefficients. 

The most likely cause for the different drift rates in the red and blue arm is chromatic etalon drift originating in a slow change of the etalon's dielectric coatings. The wavelength-dependent drift rate of the coatings follows the group delay curve of the coating stack, which indicates a slightly higher drift across the spectral range covered by the red arm, as shown in Section~\ref{subsec:Theory_Chromatic}. However, the differences between the fibers are of similar magnitude, and the MAROON-X coating stack has a very smooth and flat group delay, suggesting a very small chromatic drift if perturbed. These effects make it hard to pinpoint the source of chromatic variation.

\section{Conclusions} \label{sec:conclusions}

In this paper, we present a detailed characterization of the two calibration sources used by MAROON-X: a Laser Frequency Comb (LFC)  and a Fabry--P\'erot etalon. Our analysis of the LFC reveals several sources of variability that affect the stability and consistency of its spectral features. First, a comparison of the instrumental drift measured by the LFC in the three science fibers with that measured by the etalon in the calibration fiber, using the same sequence of DLLLE exposures, reveals a quasi-periodic modulation. We attribute this modulation to beating between the Spatial Light Modulator (SLM) refresh rate and the vibration frequency of the CCD cryocoolers. Retuning the SLM refresh rate away from the cryocooler harmonics significantly reduces the residual drift. Second, cross-correlation of neighboring DLLLE exposures reveals order-specific outliers in the red arm ($\sim$800~nm). We attribute these outliers to variations in the LFC intensity on spectral scales finer than those that can be corrected by the SLM. Their amplitude is significantly reduced in the 20~s exposures compared with the 4~s exposures.

Third, an analysis of the time-resolved line-widths (FWHM) of the LFC spectra in fiber~3 reveals a sudden change that is absent from the simultaneous etalon spectra in fiber~5. Examination of the LFC telemetry shows that this change coincides with the Photonic Crystal Fiber (PCF) injection system switching from beam-angle optimization to beam-position optimization. Finally, following the replacement of the PCF, the LFC spectra exhibited elevated background levels and non-uniform flux in several orders. We traced these features to a faulty PCF, which was subsequently replaced with a unit from a different production run. These findings highlight the need for routine monitoring of LFC line profiles, spectral flux distributions, and system telemetry to identify changes in the comb output and mitigate their potential impact on wavelength calibration. Such issues must be resolved before the LFC can serve as the primary source of wavelength calibration for MAROON-X.

The MAROON-X etalon, on the other hand, is highly stable on day-to-day timescales but gradually drifts over baselines of a few months. Owing to its short-term stability, the routine data reduction pipeline uses the etalon spectrum to construct the wavelength solution for MAROON-X. The gradual drift of the etalon introduces small, entirely instrumental variations in the wavelength solution that are difficult to measure on short timescales. However, over baselines of a few months, these variations can manifest as a linear trend in the measured MAROON-X RVs.

To investigate the long-term behavior of the etalon, we take advantage of the absolute frequency accuracy of the LFC and the short-term stability of the etalon to anchor the etalon wavelength solution to the LFC. We measure the etalon drift using DLLLE exposures by cross-correlating the LFC spectra in fibers~2, 3, and 4, calibrated using the etalon wavelength solution, against a binary mask containing the theoretical wavelengths of the comb lines detected across all exposures. Our analysis identifies three primary contributions to the etalon drift, which in turn affect the measured RVs: (1) long-term contraction of the Zerodur spacer, which produces an achromatic bulk drift; (2) changes in the mirror coatings, which produce a chromatic drift; and (3) temperature variations, which we model as achromatic, although the measured response exhibits some wavelength-dependent structure.

We model the bulk drift with the Zerodur diffusion model of \citet{1987Metro..23..145B} and the chromatic drift with a model in which it scales with the group delay of the multilayer mirror coatings. The four drift measurements made since 2016 qualitatively agree with the predicted Zerodur contraction rates. The chromatic drift follows the shape of the coating group delay and is $<40\%$ of the bulk drift. The red arm drifts significantly faster than the blue arm, at 1.67 and 1.44~cm\,s$^{-1}$\,d$^{-1}$, consistent with the chromatic drift from the mirror coatings. In contrast, we find no statistically significant difference in the temperature response between the two MAROON-X arms.

In the absence of a calibration source that provides stability on both short and long timescales, we present an LFC-anchored etalon calibration framework for MAROON-X. This approach combines the short-term stability of the etalon with the absolute frequency accuracy of the LFC. We test this framework on the RVs of HD\,3651, a benchmark RV standard star. After removing the contributions from HD\,3651\,b, we find that the residual RMS of MAROON-X is comparable to that achieved by other contemporary EPRV instruments, such as NEID, which derives its wavelength solution nightly from LFC exposures and uses its etalon only to track the drift within a night\footnote{\url{https://neid.ipac.caltech.edu/docs/NEID-DRP/algorithms.html}}. We also investigate the impact of etalon temperature variations on the measured RVs. For HD\,3651, decorrelating the RVs against the etalon temperature further reduces the residual RMS by $\sim$5\% and $\sim$2.5\% in the red and blue arms, respectively. Such improvements may be particularly important for detecting and characterizing planets with smaller RV semi-amplitudes.

Corrected for both the etalon drift and the temperature variations, the final MAROON-X residuals over a baseline of $\sim$1.2~years have an RMS of $\sim$80~cm\,s$^{-1}$, comparable to that of NEID over a slightly shorter baseline of $\sim$1~year. This scatter exceeds both the median RV uncertainties (35 and 19~cm\,s$^{-1}$ in the red and blue arms, respectively) and the residual scatter of the LFC-anchored etalon calibration itself (14 and 17~cm\,s$^{-1}$; see Figure~\ref{fig:Residual_etalon_RV}), and is similar in both arms. This suggests that the LFC-anchored etalon calibration framework performs well on sky, with the RV precision for HD\,3651 limited primarily by the star rather than by the instrument calibration. We also find that the orbit of HD\,3651 and the MAROON-X RV jitter terms for the post-July 2024 data are insensitive to the LFC-based drift priors, and the stellar RVs alone independently recover the faster drift of the red arm measured with the LFC.

Despite the analysis presented here, several aspects of the MAROON-X calibration remain insufficiently characterized. MAROON-X uses a pupil slicer to increase its spectral resolution, distributing the  light from the science target or, in our case, the LFC among the three central science fibers. Our preliminary analysis reveals several instances of fiber-dependent systematics, which may arise from differences in flux levels, and consequently SNR, among the three science fibers, but are more likely rooted in low-level systematics of the pupil slicer and the coupling into the science fibers. These effects are particularly relevant because the routine MAROON-X pipeline measures the instrumental drift using the calibration fiber and applies this correction to the science fibers, assuming that the drift is identical across all fibers. However, the limited precision of the current dataset prevents us from fully characterizing these systematics. In addition, our modeling of the wavelength-dependent effects of the etalon stack coatings provides only a qualitative description of the chromatic drift. A more detailed theoretical treatment would help predict the drift across individual spectral orders, particularly those not covered by the LFC, and thereby extend the calibration from an arm-wide correction to an order-by-order correction. Achieving these goals will require both improved measurement precision and more detailed modeling of the coating-induced drift, which we leave for future work.

\section*{Acknowledgements}
We wish to thank Chad Bender, Daniel Krolikowski, Leonardo Paredes, and Sarah Logsdon for productive discussions about the NEID LFC and the NEID DRP that inspired some of the analysis presented in this paper.

The University of Chicago group acknowledges funding for the MAROON-X project from the David and Lucile Packard Foundation, the Heising-Simons Foundation, the Gordon and Betty Moore Foundation, the Gemini Observatory, the NSF (award number 2108465), and NASA (grant number 80NSSC22K0117). 

This paper is based on observations obtained by the international Gemini Observatory, a program of NSF NOIRLab, which is managed by the Association of Universities for Research in Astronomy (AURA) under a cooperative agreement with the U.S. National Science Foundation on behalf of the Gemini Observatory partnership: the U.S. National Science Foundation (United States), National Research Council (Canada), Agencia Nacional de Investigaci\'{o}n y Desarrollo (Chile), Ministerio de Ciencia, Tecnolog\'{i}a e Innovaci\'{o}n (Argentina), Minist\'{e}rio da Ci\^{e}ncia, Tecnologia, Inova\c{c}\~{o}es e Comunica\c{c}\~{o}es (Brazil), and Korea Astronomy and Space Science Institute (Republic of Korea).
The scientific community is honored to have the opportunity to conduct astronomical research on Maunakea in Hawai‘i. We recognize and acknowledge the very significant cultural role and reverence of Maunakea to the Kanaka Maoli (Native Hawaiians) community. 

The Gemini observations are associated
with programs GN-2024A-CAL-201, GN-2024A-Q-405, GN-2024B-CAL-201, GN-2024B-Q-406, GN-2025A-CAL-201, GN-2025A-Q-409, GN-2025B-CAL-201, GN-2025B-Q-413.
This work was enabled by observations made from the Gemini North telescope. 

This paper contains data taken with the NEID instrument, which was funded by the NASA-NSF Exoplanet Observational Research (NN-EXPLORE) partnership and built by Pennsylvania State University. NEID is installed on the WIYN telescope, which is operated by the National Optical Astronomy Observatory, and the NEID archive is operated by the NASA Exoplanet Science Institute at the California Institute of Technology. NN-EXPLORE is managed by the Jet Propulsion Laboratory, California Institute of Technology under contract with the National Aeronautics and Space Administration. 

R.L. is funded by the European Union (ERC, THIRSTEE, 101164189) and acknowledges financial support from the Severo Ochoa grant CEX2021-001131-S funded by MCIN/AEI/10.13039/501100011033. Views and opinions expressed are however those of the author(s) only and do not necessarily reflect those of the European Union or the European Research Council. Neither the European Union nor the granting authority can be held responsible for them.

AI disclosure: Generative AI tools were used during this work under full author supervision. Claude (Anthropic; models Claude Opus 5.5, Claude Opus 5, and Claude Sonnet 5.5, accessed through Claude Code) was used primarily to assist with debugging analysis code and with improving the visual presentation (formatting and styling) of figures.

\facilities{Gemini:Gillett (MAROON-X), WIYN (NEID)}

\software{\texttt{astropy} \citep{2013A&A...558A..33A, 2018AJ....156..123A, 2022ApJ...935..167A},
          \texttt{dynesty} \citep{2020MNRAS.493.3132S},
          \texttt{juliet} \citep{2019MNRAS.490.2262E},
          \texttt{lmfit} \citep{matt_newville_2023_8145703},
          \texttt{matplotlib} \citep{2007CSE.....9...90H},
          \texttt{numpy} \citep{2020Natur.585..357H},
          \texttt{PyAstronomy} \citep{2019ascl.soft06010C},
          \texttt{PyEtalon} (\url{https://github.com/Stuermer/PyEtalon}),
          \texttt{RadVel} \citep{2018PASP..130d4504F},
          \texttt{scipy} \citep{2020NaMet..17..261V},
          \texttt{SERVAL} \citep{2018A&A...609A..12Z}}

\newpage
\appendix
\section{Priors and Posteriors}\label{app:prior}

\startlongtable
\begin{deluxetable*}{lccc}
\tablecaption{Priors and posteriors for both the raw and temperature-decorrelated RVs of HD\,3651. Priors are given in the units of each parameter: $\mathcal{U}(a, b)$ uniform, $\mathcal{LU}(a, b)$ log-uniform, and $\mathcal{N}(\mu, \sigma)$ normal. Posteriors are the medians with the 16th and 84th percentiles.\label{tab:posteriors}}
\tablehead{
\colhead{Parameter} & \colhead{Prior} & \colhead{Posterior (Decorrelated RVs)} & \colhead{Posterior (Raw RVs)}
}
\startdata
\multicolumn{4}{c}{\textit{Planetary Parameters}} \\
\hline
$P$ (d) & $\mathcal{N}(62.25, 1)$ & $62.2471^{+0.0025}_{-0.0025}$ & $62.2469^{+0.0025}_{-0.0025}$ \\
$K$ (m\,s$^{-1}$) & $\mathcal{U}(10, 20)$ & $16.649^{+0.081}_{-0.080}$ & $16.665^{+0.083}_{-0.082}$ \\
$t_0$ (BJD) & $\mathcal{U}(2460904.42, 2460967.42)$ & $2460951.07^{+0.18}_{-0.18}$ & $2460951.07^{+0.19}_{-0.19}$ \\
$\sqrt{e}\sin\omega$ & $\mathcal{U}(-1, 1)$ & $-0.6806^{+0.0030}_{-0.0030}$ & $-0.6804^{+0.0030}_{-0.0030}$ \\
$\sqrt{e}\cos\omega$ & $\mathcal{U}(-1, 1)$ & $-0.3873^{+0.0055}_{-0.0055}$ & $-0.3875^{+0.0056}_{-0.0056}$ \\
\hline
\multicolumn{4}{c}{\textit{Linear Trend Parameters}} \\
\hline
RV$_{\rm intercept,2024-Red}$ (m\,s$^{-1}$) & $\mathcal{U}(-100, 100)$ & $4^{+27}_{-27}$ & $4^{+27}_{-27}$ \\
RV$_{\rm slope,2024-Red}$ (cm\,s$^{-1}$\,d$^{-1}$) & $\mathcal{N}(1.67, 0.05)$ & $1.713^{+0.040}_{-0.040}$ & $1.706^{+0.040}_{-0.041}$ \\
RV$_{\rm intercept,2024-Blue}$ (m\,s$^{-1}$) & $\mathcal{U}(-100, 100)$ & $2^{+27}_{-27}$ & $3^{+27}_{-28}$ \\
RV$_{\rm slope,2024-Blue}$ (cm\,s$^{-1}$\,d$^{-1}$) & $\mathcal{N}(1.44, 0.05)$ & $1.491^{+0.039}_{-0.039}$ & $1.486^{+0.040}_{-0.039}$ \\
\hline
\multicolumn{4}{c}{\textit{Instrumental Parameters}} \\
\hline
$\gamma_{\rm 2022Jul-Red}$ (m\,s$^{-1}$) & $\mathcal{U}(-40, 40)$ & $-3.87^{+0.11}_{-0.11}$ & $-3.86^{+0.11}_{-0.11}$ \\
$\gamma_{\rm 2022Jul-Blue}$ (m\,s$^{-1}$) & $\mathcal{U}(-40, 40)$ & $-4.70^{+0.10}_{-0.10}$ & $-4.71^{+0.10}_{-0.10}$ \\
$\gamma_{\rm 2022Jul-Red-2021Aug-Red}$ (m\,s$^{-1}$) & $\mathcal{N}(-8.54, 0.71)$ & $-8.61^{+0.21}_{-0.21}$ & $-8.61^{+0.21}_{-0.21}$ \\
$\gamma_{\rm 2022Jul-Blue-2021Aug-Blue}$ (m\,s$^{-1}$) & $\mathcal{N}(-5.61, 0.71)$ & $-5.98^{+0.19}_{-0.18}$ & $-5.98^{+0.19}_{-0.19}$ \\
$\gamma_{\rm 2022Jul-Red-2021Nov-Red}$ (m\,s$^{-1}$) & $\mathcal{N}(-6.79, 0.71)$ & $-6.76^{+0.15}_{-0.15}$ & $-6.75^{+0.15}_{-0.15}$ \\
$\gamma_{\rm 2022Jul-Blue-2021Nov-Blue}$ (m\,s$^{-1}$) & $\mathcal{N}(-3.76, 0.71)$ & $-4.75^{+0.19}_{-0.18}$ & $-4.74^{+0.18}_{-0.18}$ \\
$\gamma_{\rm 2022Jul-Red-2022May-Red}$ (m\,s$^{-1}$) & $\mathcal{N}(-1.61, 0.72)$ & $-2.43^{+0.38}_{-0.31}$ & $-2.44^{+0.36}_{-0.31}$ \\
$\gamma_{\rm 2022Jul-Blue-2022May-Blue}$ (m\,s$^{-1}$) & $\mathcal{N}(-0.9, 0.71)$ & $-1.63^{+0.30}_{-0.26}$ & $-1.63^{+0.30}_{-0.26}$ \\
$\gamma_{\rm 2022Jul-Red-2023Jul-Red}$ (m\,s$^{-1}$) & $\mathcal{N}(-0.23, 0.71)$ & $-0.12^{+0.21}_{-0.21}$ & $-0.13^{+0.21}_{-0.21}$ \\
$\gamma_{\rm 2022Jul-Blue-2023Jul-Blue}$ (m\,s$^{-1}$) & $\mathcal{N}(0.16, 0.71)$ & $0.56^{+0.22}_{-0.22}$ & $0.56^{+0.22}_{-0.22}$ \\
$\gamma_{\rm 2022Jul-Red-2023Oct-Red}$ (m\,s$^{-1}$) & $\mathcal{N}(7.95, 0.71)$ & $7.91^{+0.21}_{-0.21}$ & $7.91^{+0.21}_{-0.21}$ \\
$\gamma_{\rm 2022Jul-Blue-2023Oct-Blue}$ (m\,s$^{-1}$) & $\mathcal{N}(7.93, 0.71)$ & $7.46^{+0.25}_{-0.24}$ & $7.44^{+0.24}_{-0.24}$ \\
$\gamma_{\rm 2022Jul-Red-2023Nov-Red}$ (m\,s$^{-1}$) & $\mathcal{N}(8.95, 0.71)$ & $9.26^{+0.36}_{-0.40}$ & $9.27^{+0.36}_{-0.39}$ \\
$\gamma_{\rm 2022Jul-Blue-2023Nov-Blue}$ (m\,s$^{-1}$) & $\mathcal{N}(8.72, 0.71)$ & $8.48^{+0.28}_{-0.26}$ & $8.50^{+0.28}_{-0.26}$ \\
$\gamma_{\rm 2022Jul-Red-2023Dec-Red}$ (m\,s$^{-1}$) & $\mathcal{N}(9.33, 0.81)$ & $8.80^{+0.19}_{-0.18}$ & $8.79^{+0.18}_{-0.18}$ \\
$\gamma_{\rm 2022Jul-Blue-2023Dec-Blue}$ (m\,s$^{-1}$) & $\mathcal{N}(9.09, 0.84)$ & $9.10^{+0.19}_{-0.19}$ & $9.10^{+0.19}_{-0.19}$ \\
$\gamma_{\rm 2024-Blue}$ (m\,s$^{-1}$) & $\mathcal{U}(-40, 40)$ & $0^{+27}_{-27}$ & $0^{+28}_{-27}$ \\
$\gamma_{\rm 2024-Red}$ (m\,s$^{-1}$) & $\mathcal{U}(-40, 40)$ & $0^{+27}_{-27}$ & $1^{+27}_{-27}$ \\
$\gamma_{\rm NEID}$ (m\,s$^{-1}$) & $\mathcal{U}(-40, 40)$ & $-1.69^{+0.07}_{-0.07}$ & $-1.69^{+0.08}_{-0.08}$ \\
$\sigma_{\rm 2021Aug-Blue}$ (m\,s$^{-1}$) & $\mathcal{LU}(0.1, 10)$ & $0.32^{+0.17}_{-0.11}$ & $0.32^{+0.17}_{-0.12}$ \\
$\sigma_{\rm 2021Aug-Red}$ (m\,s$^{-1}$) & $\mathcal{LU}(0.1, 10)$ & $0.26^{+0.22}_{-0.12}$ & $0.27^{+0.21}_{-0.12}$ \\
$\sigma_{\rm 2021Nov-Blue}$ (m\,s$^{-1}$) & $\mathcal{LU}(0.1, 10)$ & $0.70^{+0.14}_{-0.11}$ & $0.69^{+0.14}_{-0.11}$ \\
$\sigma_{\rm 2021Nov-Red}$ (m\,s$^{-1}$) & $\mathcal{LU}(0.1, 10)$ & $0.28^{+0.14}_{-0.12}$ & $0.28^{+0.14}_{-0.12}$ \\
$\sigma_{\rm 2022Jul-Blue}$ (m\,s$^{-1}$) & $\mathcal{LU}(0.1, 10)$ & $0.60^{+0.09}_{-0.07}$ & $0.60^{+0.09}_{-0.07}$ \\
$\sigma_{\rm 2022Jul-Red}$ (m\,s$^{-1}$) & $\mathcal{LU}(0.1, 10)$ & $0.62^{+0.11}_{-0.09}$ & $0.62^{+0.11}_{-0.09}$ \\
$\sigma_{\rm 2022May-Blue}$ (m\,s$^{-1}$) & $\mathcal{LU}(0.1, 10)$ & $0.55^{+0.33}_{-0.20}$ & $0.56^{+0.34}_{-0.20}$ \\
$\sigma_{\rm 2022May-Red}$ (m\,s$^{-1}$) & $\mathcal{LU}(0.1, 10)$ & $0.62^{+0.44}_{-0.27}$ & $0.62^{+0.42}_{-0.27}$ \\
$\sigma_{\rm 2023Dec-Blue}$ (m\,s$^{-1}$) & $\mathcal{LU}(0.1, 10)$ & $0.61^{+0.14}_{-0.11}$ & $0.61^{+0.14}_{-0.11}$ \\
$\sigma_{\rm 2023Dec-Red}$ (m\,s$^{-1}$) & $\mathcal{LU}(0.1, 10)$ & $0.47^{+0.14}_{-0.11}$ & $0.47^{+0.14}_{-0.11}$ \\
$\sigma_{\rm 2023Jul-Blue}$ (m\,s$^{-1}$) & $\mathcal{LU}(0.1, 10)$ & $0.66^{+0.18}_{-0.13}$ & $0.66^{+0.18}_{-0.13}$ \\
$\sigma_{\rm 2023Jul-Red}$ (m\,s$^{-1}$) & $\mathcal{LU}(0.1, 10)$ & $0.55^{+0.19}_{-0.14}$ & $0.55^{+0.18}_{-0.14}$ \\
$\sigma_{\rm 2023Nov-Blue}$ (m\,s$^{-1}$) & $\mathcal{LU}(0.1, 10)$ & $0.25^{+0.38}_{-0.12}$ & $0.26^{+0.42}_{-0.13}$ \\
$\sigma_{\rm 2023Nov-Red}$ (m\,s$^{-1}$) & $\mathcal{LU}(0.1, 10)$ & $0.38^{+0.64}_{-0.22}$ & $0.39^{+0.65}_{-0.23}$ \\
$\sigma_{\rm 2023Oct-Blue}$ (m\,s$^{-1}$) & $\mathcal{LU}(0.1, 10)$ & $0.66^{+0.22}_{-0.15}$ & $0.65^{+0.22}_{-0.15}$ \\
$\sigma_{\rm 2023Oct-Red}$ (m\,s$^{-1}$) & $\mathcal{LU}(0.1, 10)$ & $0.40^{+0.21}_{-0.16}$ & $0.40^{+0.21}_{-0.16}$ \\
$\sigma_{\rm 2024-Blue}$ (m\,s$^{-1}$) & $\mathcal{LU}(0.1, 10)$ & $0.78^{+0.08}_{-0.07}$ & $0.80^{+0.08}_{-0.07}$ \\
$\sigma_{\rm 2024-Red}$ (m\,s$^{-1}$) & $\mathcal{LU}(0.1, 10)$ & $0.76^{+0.08}_{-0.07}$ & $0.79^{+0.09}_{-0.08}$ \\
$\sigma_{\rm NEID}$ (m\,s$^{-1}$) & $\mathcal{LU}(0.1, 10)$ & $0.71^{+0.06}_{-0.06}$ & $0.70^{+0.06}_{-0.06}$ \\
\enddata
\end{deluxetable*}

\begin{figure*}
    \centering
    \includegraphics[width=\textwidth]{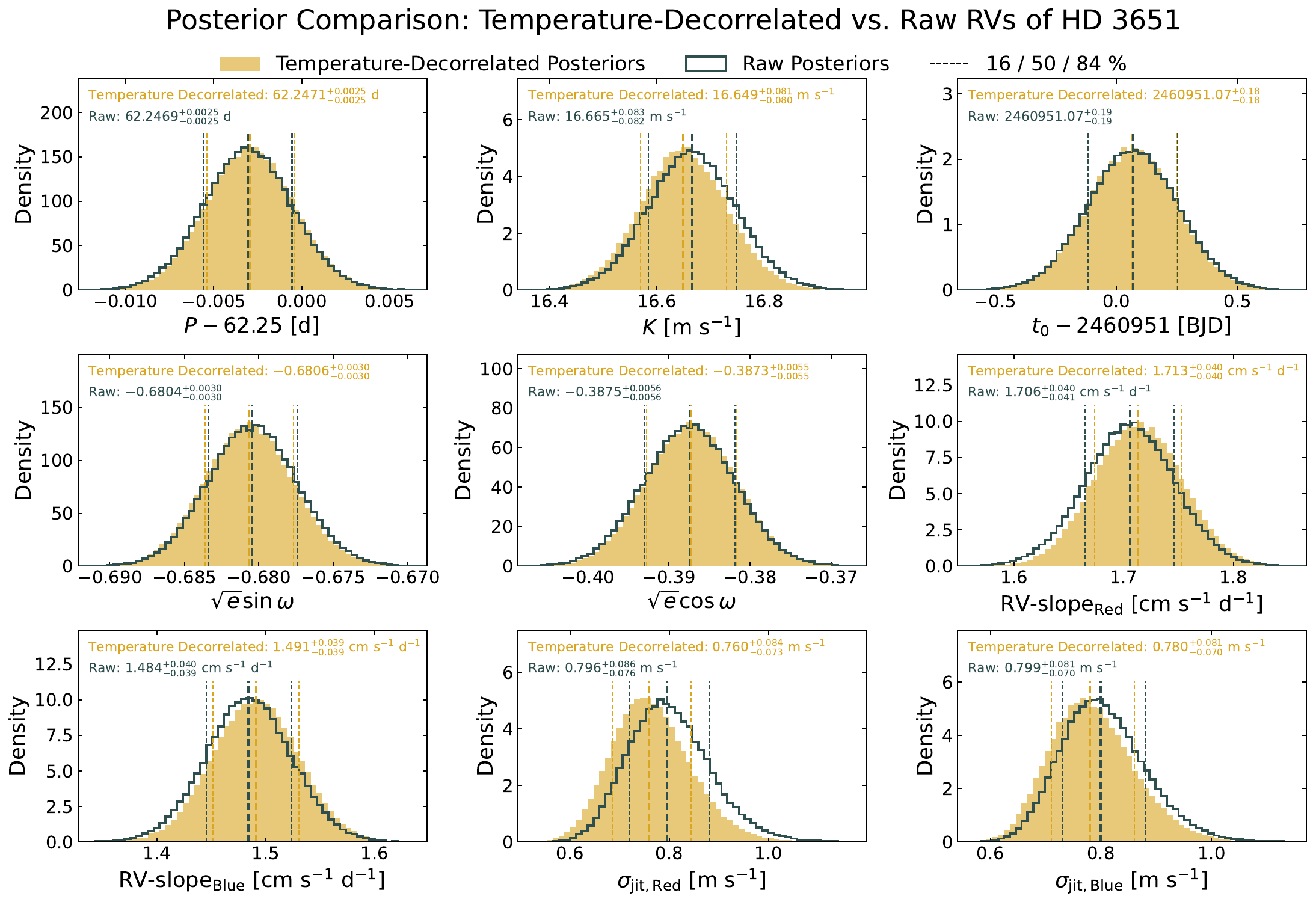}
    \caption{Posterior distributions of the five planetary parameters along with the drift and jitter terms of each arm from the two fits to the HD\,3651 RVs: one using the raw MAROON-X RVs (dark green outline) and one using the RVs decorrelated against the etalon temperature (filled mustard). The dashed vertical lines mark the 16th, 50th, and 84th percentiles of each posterior, and the corresponding values are listed in each panel.}
    \label{fig:posterior_comp}
\end{figure*}
%\begin{figure*}
%    \centering
%    \includegraphics[width=\textwidth]{Fiber3-etalon-Drift-NoGaps_SLM.pdf}
%    \caption{Raw, per-order RVs for Fiber~3 calculated from the DLLLE frames acquired between November 2024 and March 2025. During this period, the SLM correction frequency was close to the MAROON-X CCD cryocooler frequency, producing the observed quasi-periodic RV modulation. The layout and color scheme follow Figure~\ref{fig:Raw_etalon_RV}.}
%    \label{fig:SLM_etalon_RVs}
%\end{figure*}

%% For this sample we use BibTeX plus aasjournalv7.bst to generate the

\bibliography{sample701}{}
\bibliographystyle{aasjournalv7}



\end{document}